\documentclass{aa}

\usepackage{graphicx}
\usepackage{txfonts}
\usepackage{placeins}
\usepackage{amsmath}
\usepackage{xcolor}
\usepackage[hidelinks]{hyperref}

\newcommand{\Gmag}{17.06}  
\newcommand{\sepTert}{358}  
\newcommand{\paTert}{65.8}  
\newcommand{\dGcat}{3.64}  
\newcommand{\muCatEast}{-0.07}  
\newcommand{\muCatNorth}{+1.69}  
\newcommand{\sourceIdPrimary}{4782697464239167232}  
\newcommand{\sourceIdTertiary}{4782697464239167104}  
\newcommand{\Ntransits}{81}  
\newcommand{\nSampAL}{12}  
\newcommand{\nPixAC}{12}  
\newcommand{\qEuclid}{4.54}  
\newcommand{\qEuclidErr}{0.35}  
\newcommand{\qPrior}{4.31}  
\newcommand{\qPriorErr}{1.01}  
\newcommand{\Pbin}{1647}  
\newcommand{\PbinErr}{58}  
\newcommand{\eBin}{0.904}  
\newcommand{\eBinErr}{0.065}  
\newcommand{\PbinLow}{1583}  
\newcommand{\PbinHigh}{1721}  
\newcommand{\orbitJitter}{0.19}  
\newcommand{\orbitJitterErr}{0.07}  
\newcommand{\orbitClipSigma}{5}  
\newcommand{\nCut}{18}  
\newcommand{\nKept}{451}  
\newcommand{\nOrbitClipped}{2}  
\newcommand{\nOrbitUsed}{449}  
\newcommand{\chiSqOrbit}{437.5}  
\newcommand{\dofOrbit}{436}  
\newcommand{\plxOrbit}{0.832}  
\newcommand{\plxOrbitErr}{0.050}  
\newcommand{\orbPmra}{17.386}  
\newcommand{\orbPmraErr}{0.086}  
\newcommand{\orbPmdec}{-54.709}  
\newcommand{\orbPmdecErr}{0.052}  
\newcommand{\aZero}{7.71}  
\newcommand{\aZeroErr}{1.60}  
\newcommand{\incl}{41.5}  
\newcommand{\inclErr}{5.2}  
\newcommand{\omegaPeri}{304.2}  
\newcommand{\omegaPeriErr}{28.0}  
\newcommand{\OmegaNode}{0.2}  
\newcommand{\OmegaNodeErr}{29.8}  
\newcommand{\orbTp}{59263}  
\newcommand{\orbTpErr}{68}  
\newcommand{\fMassBest}{39}  
\newcommand{\fMassLowTwoSigma}{21}  
\newcommand{\minSepAlongScan}{120}  
\newcommand{\nTransitsFit}{65}  
\newcommand{\nTransitsClose}{16}  
\newcommand{\nTransitsOrbit}{52}  
\newcommand{\nSamplesFit}{780}  
\newcommand{\nWindowsLeftOut}{2}  
\newcommand{\sampleClipSigma}{10}  
\newcommand{\kernelSpacing}{40}  
\newcommand{\nSearchNumbers}{88}  
\newcommand{\nSolvedNumbers}{130}  
\newcommand{\chiSqWindows}{778}  
\newcommand{\qFit}{4.43}  
\newcommand{\qFitErr}{0.06}  
\newcommand{\noiseFloor}{12.6}  
\newcommand{\noiseFloorErr}{1.9}  
\newcommand{\noiseFlank}{3.7}  
\newcommand{\noiseFlankErr}{0.4}  
\newcommand{\placeErrMin}{3.6}  
\newcommand{\placeErrMedian}{7.3}  
\newcommand{\placeErrMax}{18.5}  
\newcommand{\chiSqShoulder}{2.1}  
\newcommand{\figOneYear}{2018.53}  
\newcommand{\figOneField}{1}  
\newcommand{\figOnePlace}{321}  
\newcommand{\figOnePlaceErr}{5}  
\newcommand{\figOneCrossings}{8}  
\newcommand{\dEast}{326.82}  
\newcommand{\dEastErr}{6.01}  
\newcommand{\dNorth}{131.37}  
\newcommand{\dNorthErr}{6.62}  
\newcommand{\muEast}{-0.073}  
\newcommand{\muEastErr}{0.821}  
\newcommand{\muNorth}{-1.414}  
\newcommand{\muNorthErr}{0.894}  
\newcommand{\relPlx}{-0.54}  
\newcommand{\relPlxErr}{1.85}  
\newcommand{\placeJitter}{6.9}  
\newcommand{\placeJitterErr}{1.3}  
\newcommand{\chiSqPlacesNoJitter}{132}  
\newcommand{\chanceZeroMotion}{0.29}  
\newcommand{\chanceCatalogue}{0.009}  
\newcommand{\nCloseBeyondThree}{4}  
\newcommand{\chanceCatalogueVariantLow}{0.005}  
\newcommand{\chanceCatalogueVariantHigh}{0.030}  
\newcommand{\variantShiftSigma}{0.8}  
\newcommand{\chanceAlign}{\ensuremath{1.15\times10^{-4}}}  
\newcommand{\Nbright}{88}  
\newcommand{\areaBright}{0.0237}  
\newcommand{\sepAlign}{0.358}  
\newcommand{\nPsfStars}{14}  
\newcommand{\nPsfRounds}{4}  
\newcommand{\nInjection}{42}  
\newcommand{\placeErrEuclidEast}{11}  
\newcommand{\placeErrEuclidNorth}{8.3}  
\newcommand{\nBlended}{27}  
\newcommand{\nTertTransits}{17}  
\newcommand{\raPrimaryDeg}{65.0210680}  
\newcommand{\decPrimaryDeg}{-49.3097398}  
\newcommand{\raTertiaryDeg}{65.0212047}  
\newcommand{\decTertiaryDeg}{-49.3096984}  
\newcommand{\GmagTert}{20.69}  
\newcommand{\bpRpPrimary}{1.08}  
\newcommand{\plxPrimaryCat}{0.743}  
\newcommand{\plxPrimaryCatErr}{0.064}  
\newcommand{\pmraPrimaryCat}{17.674}  
\newcommand{\pmraPrimaryCatErr}{0.035}  
\newcommand{\pmdecPrimaryCat}{-54.815}  
\newcommand{\pmdecPrimaryCatErr}{0.036}  
\newcommand{\plxTertiaryCat}{0.009}  
\newcommand{\plxTertiaryCatErr}{0.357}  
\newcommand{\pmraTertiaryCat}{17.314}  
\newcommand{\pmraTertiaryCatErr}{0.271}  
\newcommand{\pmdecTertiaryCat}{-53.021}  
\newcommand{\pmdecTertiaryCatErr}{0.459}  
\newcommand{\placeScatterEuclidRms}{5.0}  
\newcommand{\injChange}{3}  
\newcommand{\injResponseMin}{84}  
\newcommand{\injResponseMax}{96}  
\newcommand{\colourDiffMeasured}{+0.03}  
\newcommand{\colourDiffMeasuredErr}{0.08}  
\newcommand{\EBVMap}{0.011}  
\newcommand{\isochroneAge}{10}  
\newcommand{\MHGridMin}{-2}  
\newcommand{\MHGridMax}{0}  
\newcommand{\qEuclidSameVisit}{5.41}  
\newcommand{\qEuclidSys}{0.87}  
\newcommand{\qEuclidErrTotal}{0.94}  
\newcommand{\colourDiffMeasuredErrTotal}{0.22}  
\newcommand{\pdcNtransits}{52}  
\newcommand{\pdcPeriodCorrected}{1339}  
\newcommand{\pdcPeriodPlain}{90}  
\newcommand{\plxBiasZ}{-0.060}  
\newcommand{\plxBiasPlxCorr}{0.893}  
\newcommand{\plxBiasFmBest}{32}  
\newcommand{\plxBiasFmLowTwoSigma}{17}  
\newcommand{\plxBiasFmErr}{19}  
\newcommand{\massPrimaryAdopted}{0.6}  
\newcommand{\MbhBestCorrPrimaryOne}{34}  
\newcommand{\MGPrimaryCorr}{6.81}  
\newcommand{\MGTertiaryCorr}{10.19}  
\newcommand{\MGPrimaryErrCorr}{0.12}  
\newcommand{\MGTertiaryErrCorr}{0.12}  
\newcommand{\aPhotAUCorr}{8.6}  
\newcommand{\aPhotAUCorrErr}{1.8}  
\newcommand{\MbhBestCorr}{33}  
\newcommand{\aRelMasCorr}{7.85}  
\newcommand{\aRelMasCorrErr}{1.56}  
\newcommand{\aRelAUCorr}{8.8}  
\newcommand{\aRelAUCorrErr}{1.7}  
\newcommand{\sepAUCorr}{396}  
\newcommand{\sepAUCorrErr}{22}  
\newcommand{\ratioOuterInnerCorr}{45}  
\newcommand{\vOrbTertCorr}{8.7}  
\newcommand{\MbhBoundCorr}{18}  
\newcommand{\vEscBoundCorr}{9.1}  
\newcommand{\muBoundMaxCorr}{1.72}  
\newcommand{\MHReference}{-1}  
\newcommand{\massPrimaryRef}{0.60}  
\newcommand{\massTertiaryRef}{0.26}  
\newcommand{\injFluxRatio}{5}  
\newcommand{\injRecovered}{5.23}  
\newcommand{\injTestFactor}{1.045}  
\newcommand{\nispInjected}{8}  
\newcommand{\nispFrameErrMin}{4}  
\newcommand{\nispFrameErrMax}{6}  
\newcommand{\qNispY}{6.5}  
\newcommand{\qNispYErr}{2.3}  
\newcommand{\nNispFramesY}{4}  
\newcommand{\qNispH}{9.9}  
\newcommand{\qNispHErr}{2.8}  
\newcommand{\nNispFramesH}{3}  
\newcommand{\nPrimaryTest}{13}  
\newcommand{\primaryTestRms}{0.9}  
\newcommand{\primaryTestErr}{1.2}  
\newcommand{\primaryTestChiSq}{7.8}  
\newcommand{\primaryTestProb}{0.85}  
\newcommand{\galRVMax}{400}  
\newcommand{\galLatAbs}{45}  
\newcommand{\galRsun}{8.2}  
\newcommand{\galVc}{238}  
\newcommand{\galVphiRef}{100}  
\newcommand{\galVtanCorr}{305}  
\newcommand{\galVzRefCorr}{138}  
\newcommand{\vInwardMinCorr}{169}  
\newcommand{\vInwardMaxCorr}{351}  
\newcommand{\muRelTotal}{1.4}  
\newcommand{\muRelPrecision}{1.5}  
\newcommand{\convFactorMin}{0.74}  
\newcommand{\convFactorMax}{1.16}  
\newcommand{\convFactor}{0.95}  
\newcommand{\convFactorErr}{0.21}  
\newcommand{\eBinLow}{0.83}  
\newcommand{\sepCat}{354}  
\newcommand{\paCat}{65.1}  
\newcommand{\orbGaiaErrMedian}{0.60}  
\newcommand{\orbGaiaErrMax}{1.0}  
\newcommand{\orbEuclidErrEast}{1.7}  
\newcommand{\orbEuclidErrNorth}{1.2}  
\newcommand{\orbMuShiftMax}{0.01}  
\newcommand{\orbNuEffAssumed}{1.43}  
\newcommand{\orbColorShift}{+0.079}  
\newcommand{\orbColorShiftErr}{0.013}  
\newcommand{\orbNuEff}{1.509}  
\newcommand{\orbColorPrior}{0.085}  
\newcommand{\orbNuEffPhot}{1.512}  
\newcommand{\orbColorDisplacementRms}{0.21}  
\newcommand{\orbColorDeltaLnL}{33}  
\newcommand{\orbitJitterNoColor}{0.25}  

\newcommand{\expectedGFluxRatio}{\fpeval{round(\qPrior,1)}\pm\fpeval{round(\qPriorErr,1)}\ifdim\fpeval{round(\qPriorErr,1)}pt=\fpeval{round(\qPriorErr,0)}pt .0\fi}
\newcommand{\xpMetallicityRange}{$-1.1$ to $-1.0$}
\newcommand{\galSpeedRounded}[1]{\fpeval{10*floor(#1/10+0.5)}}

\begin{document}

\title{A bound tertiary to a dormant black hole}
\subtitle{Relative astrometry from epoch images of Gaia BH42}

\author{S. Shahaf\inst{\ref{inst:mpia}} \and K. El-Badry\inst{\ref{inst:caltech}} \and H.-W. Rix\inst{\ref{inst:mpia}} \and L.~Betancourt\inst{\ref{inst:caltech}} \and M.~Fouesneau\inst{\ref{inst:mpia}} \and C.~Lam\inst{\ref{inst:ipac}} \and J.~Li\inst{\ref{inst:mpia}} \and\\ K.~Maltsev\inst{\ref{inst:mpia}} \and J.~M\"uller-Horn\inst{\ref{inst:mpia},\ref{inst:uni-hd}} \and B.~Pennell\inst{\ref{inst:mpia},\ref{inst:uni-hd}} \and D.~Rowan\inst{\ref{inst:berkeley}} \and C.~Shariat\inst{\ref{inst:caltech}} \and M.~Stoop\inst{\ref{inst:mpia}}}

\institute{{Max Planck Institute for Astronomy, K\"onigstuhl 17, 69117 Heidelberg, Germany \label{inst:mpia}}
           \and {California Institute of Technology, Pasadena, CA 91125, USA \label{inst:caltech}}
           \and {IPAC, Mail Code 314-6, Caltech, 1200 E. California Blvd., Pasadena CA 91125 \label{inst:ipac}}
           \and {Fakultät für Physik und Astronomie, Universität Heidelberg, Im Neuenheimer Feld 226, 69120 Heidelberg, Germany \label{inst:uni-hd}}
           \and {Department of Astronomy, University of California, Berkeley, CA 94720, USA \label{inst:berkeley}}}

\date{}

\abstract
{\textit{Gaia} astrometry has revealed dormant black holes in binaries with a luminous star. A distant tertiary can constrain the mass loss and natal kick associated with black-hole formation. We test whether a faint star 358\,mas from a dormant black-hole binary found in \textit{Gaia} DR4 is bound to it, and measure its properties. The star is about 3.6\,mag fainter than the luminous primary in the \textit{Gaia} catalog. \textit{Gaia} flags its astrometry as unreliable, but the star is visible in individual DR4 epoch images. We fit both stars in the epoch images of the primary to measure their along-scan separation in each of 65 transits. We combine these measurements with the orbit of the primary and a resolved \textit{Euclid} VIS image to determine the relative motion of the tertiary. The proper motion of the tertiary relative to the binary barycenter is $(\fpeval{round(\muEast,1)}\pm\fpeval{round(\muEastErr,1)}, \fpeval{round(\muNorth,1)}\pm\fpeval{round(\muNorthErr,1)})$\,mas\,yr$^{-1}$, consistent with zero and compatible with a bound orbit. The photometry of the tertiary is consistent with a low-mass, metal-poor main-sequence star at the distance of the binary. The small angular separation and the common proper motion of the two stars along an unusual Galactic trajectory strongly favor a physical association. The tertiary is most likely bound, at a projected separation of about \fpeval{round(\sepAUCorr,-1)}\,au, making the system a hierarchical triple. The proper motion and parallax alone imply halo-like kinematics. The system resembles \textit{Gaia} BH3 in its high black-hole mass, its metal-poor luminous companion and its Galactic motion. We show that \textit{Gaia} epoch images can recover the relative motion of close companions even when blending compromises their catalog astrometry.}


\maketitle
\nolinenumbers

\section{Introduction}
\label{sec:intro}

\textit{Gaia} astrometry has revealed a population of dormant stellar-mass black holes through the orbital motion of their luminous companions \citep{ElBadry2023BH1,ElBadry2023BH2,GaiaCollaboration2024BH3}. The fourth data release (DR4) revealed 23 previously unknown systems of this kind \citep{GaiaCollaboration2026BH}.

Mass loss and a natal kick during black-hole formation can disrupt a wide orbit \citep{LuNaoz2019}. If a distant tertiary was already bound to the binary at the time of collapse, its survival constrains both processes \citep{Burdge2024,Shariat2025}. Such constraints are particularly valuable because black holes appear to receive a wide range of natal kicks \citep{Nagarajan2025Kicks}. Among black-hole low-mass X-ray binaries, V404~Cyg is the only confirmed hierarchical triple to date \citep{Burdge2024,Nagarajan2026}. An imaging search around other black-hole and neutron-star binaries found no additional confirmed tertiaries \citep{Nagarajan2026}. A search for wide companions to the dormant black holes identified by \textit{Gaia} DR4 found a promising tertiary candidate around \textit{Gaia} BH7, at a projected separation of about $10^4$\,au \citep{Tanikawa2026}.

Here we report a candidate tertiary to a dormant black-hole binary identified by El-Badry et al. (in prep.) in \textit{Gaia} DR4. The two stars are blended in the \textit{Gaia} images, and the catalog flags the astrometry of the tertiary as potentially unreliable \citep{Hernandez2026}. The tertiary is nevertheless visible in individual \textit{Gaia} transits (Fig.~\ref{fig:gaiadata}c). We fit both stars in the epoch images and combine these measurements with a resolved \textit{Euclid} image. We measure the motion of the tertiary relative to the binary barycenter, test whether it is bound and compare its photometry with that expected for a companion of the same age and composition as the primary.

Section~\ref{sec:data} describes the system and the observations. We present the method in Sect.~\ref{sec:method}, the results in Sect.~\ref{sec:results} and their implications in Sect.~\ref{sec:discussion}. The appendices describe the preparation of the \textit{Gaia} images and the line-spread function (Appendix~\ref{app:reduction}), the astrometric orbit of the primary (Appendix~\ref{app:orbitsec}), the \textit{Euclid} measurements (Appendix~\ref{app:models}) and the statistical model and its validation (Appendix~\ref{app:window}).
\section{The system and observations}
\label{sec:data}

\begin{figure*}
  \centering
  \includegraphics[width=\textwidth]{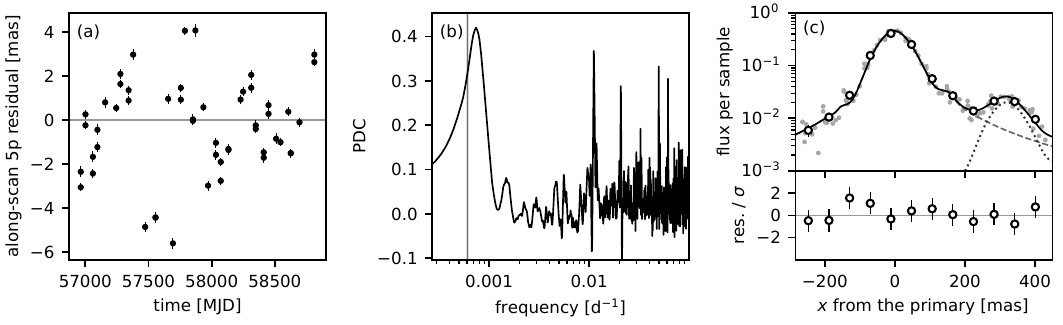}
  \caption{\textit{Gaia} astrometry and epoch images of the primary.
    (a) Along-scan residuals of the primary after a five-parameter fit (no orbit), one weighted mean per transit
        (\pdcNtransits\ transits, \nKept\ positions).
    (b) PDC periodogram of the residuals in (a) after accounting for scan angle. The vertical line marks the best-fitting orbital period of \Pbin\,d. The gray band shows the $1\sigma$ interval from the period scan (Appendix~\ref{app:orbit}). The narrow peaks at higher frequencies come from the scanning law.
    (c) One transit (field of view \figOneField, \figOneYear), against the distance from the primary along the scan.
        The gray points are the samples of its \figOneCrossings\ CCD crossings and the open circles the averaged window.
        The dashed, dotted and solid lines are the model of the primary, of the tertiary and their sum. The lower part
        shows the residual of the averaged window over its error. The along-scan separation in this transit is
        \figOnePlace\,$\pm$\,\figOnePlaceErr\,mas.}
  \label{fig:gaiadata}
\end{figure*}

\textit{Gaia} DR4 \sourceIdPrimary\ was identified by El-Badry et al. (in prep.; BH42 therein) as a dormant black-hole binary with an orbital period of about 1600\,d. The luminous primary has $G\simeq\fpeval{round(\Gmag,0)}$. A second source, \textit{Gaia} DR4 \sourceIdTertiary, lies about \fpeval{round(\sepTert/1000,2)}\arcsec\ from the primary and is about \fpeval{round(\dGcat,1)}\,mag fainter in $G$. We refer to this source as the tertiary. The DR4 catalog flags both the astrometry and the $G$-band photometry of the tertiary as potentially unreliable (Table~\ref{tab:system}). Throughout this work, we refer to the luminous star in the inner binary as the primary and to its black-hole companion as the secondary.

Of the 89 \textit{Gaia} transits of the primary between 2014 and 2020, \Ntransits\ pass the quality cuts described in Appendix~\ref{app:reduction}. DR4 provides both the along-scan positions of the primary and the individual images from which these positions were derived \citep{GaiaCollaboration2026DR4,Hernandez2026}. The residuals of a five-parameter astrometric fit to the primary show a periodic signal (Fig.~\ref{fig:gaiadata}a). The astrometric phase distance correlation (PDC) periodogram \citep{Zucker2018,Binnenfeld2023} peaks at \pdcPeriodPlain\,d. We account for the dependence on scan angle using semi-partial distance correlation, adapting the method of \citet{Binnenfeld2022}. The strongest peak then occurs at \pdcPeriodCorrected\,d (Fig.~\ref{fig:gaiadata}b). The orbital period lies on the long-period flank of this peak. 

During each transit, a source crosses a sequence of CCDs in the astrometric field (AF) of the \textit{Gaia} focal plane, labeled AF1 through AF9. At the brightness of the primary, the pixels perpendicular to the scan direction are summed on board, producing a one-dimensional image along the scan direction, called a window \citep{GaiaCollaboration2016}. The windows contain light from both stars. As the scan direction changes between transits, so does their projected separation. In some transits, the tertiary is clearly visible as a second peak in the intensity profile (Fig.~\ref{fig:gaiadata}c).

\begin{figure*}
  \centering
  \includegraphics[width=\textwidth]{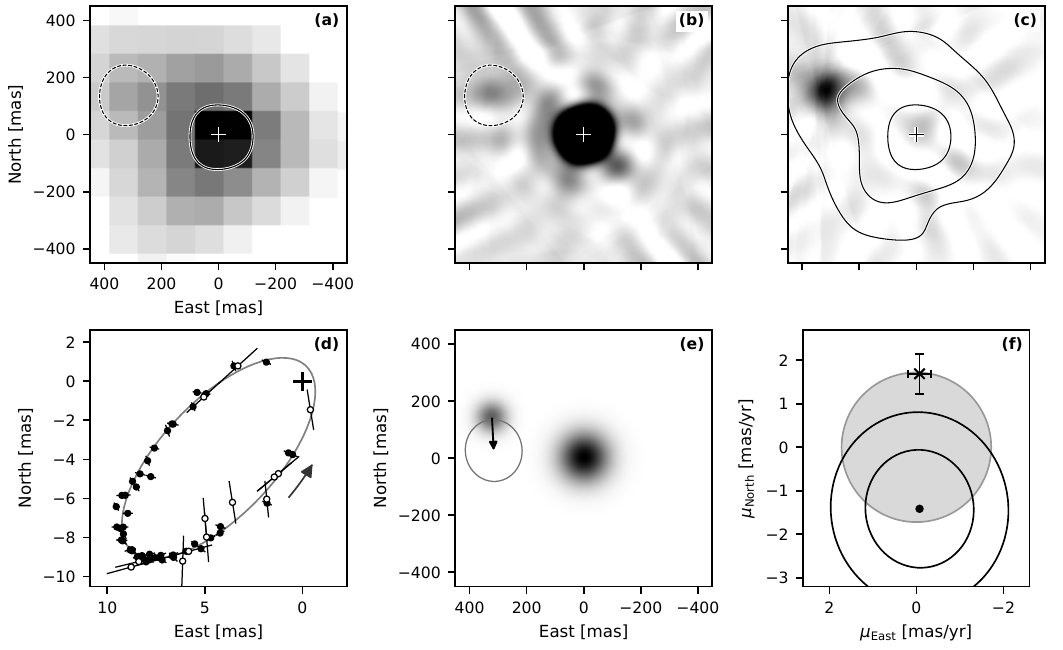}
  \caption{The tertiary on the sky (top) and the fit (bottom). Panels (a), (b), (c) and (e) show the same region of
    the sky, $\pm450$\,mas around the primary, North up and East left.
    (a) \textit{Euclid} VIS image. The scale runs from the level at the edge of the box (white) to the peak (black),
        with a power of 0.4.
    (b) The \textit{Gaia} image, reconstructed by filtered back-projection of one averaged window per transit, for all
        \Ntransits\ transits \citep{Shahaf2026Scene}. The scale saturates at 10\% of the peak.
    (c) The same with the model of the primary removed. The contours are the \textit{Euclid} two-source model at 50,
        10 and 2\% of its peak.
        In (a) and (b) the cross marks the primary and the dashed outline the half maximum of the tertiary in the
        \textit{Euclid} model. The images in (b) and (c) are a visualization, and no number is taken from them. They use
        all transits, also the \nTransitsClose\ inside \minSepAlongScan\,mas that the fit leaves out.
    (d) Orbit of the primary about the barycenter. Filled circles show the weighted mean \textit{Gaia} position in each transit used in the orbit fit. Open circles show the positions recovered from the \nPrimaryTest\ blended transits excluded from the fit. The error bars lie along the scan direction and include the fitted jitter for the filled circles.
    (e) The fitted scene at the \textit{Euclid} epoch. The arrow is the displacement of the tertiary relative to the
        barycenter over 80\,yr, and the ellipse its 1$\sigma$ region.
    (f) Proper motion of the tertiary relative to the binary barycenter. The dot marks our best fit and the cross the catalog estimate. The ellipses enclose 68.3\% and 95.4\% of the fitted Gaussian distribution. The gray disk shows the escape limit of $\muBoundMaxCorr$\,mas\,yr$^{-1}$ for the $2\sigma$ lower limit on the black-hole mass (Sect.~\ref{sec:bound}).}
  \label{fig:scene}
\end{figure*}

\textit{Euclid} observes the same field with two instruments, the visible imager (VIS) and the Near Infrared Spectrometer and Photometer (NISP). The VIS mosaic from the first quick data release (Q1; \citealt{EuclidCollaboration2026Q1}) resolves the pair (Fig.~\ref{fig:scene}a). The VIS observing sequence includes four nominal and two short exposures \citep{EuclidCollaboration2026VISQ1}. The MER pipeline combines both types of exposure into a mosaic and generally excludes flagged pixels \citep{EuclidCollaboration2026VISQ1,EuclidCollaboration2026MER}. The primary saturates in the nominal exposures but remains unsaturated in the short ones. We therefore infer that the short exposures supply the core of the primary in the mosaic. We use the Q1 VIS image at epoch $t_E=2024.69$ and the corresponding noise and flag maps. We also use VIS images from \textit{Euclid} DR1 and NISP images in the $Y_E$ and $H_E$ bands.

\section{Method}
\label{sec:method}
We measure the proper motion of the tertiary relative to the binary barycenter and its flux ratio to the luminous primary. We follow the scene reconstruction method of \citet{Shahaf2026Scene}, which models the observed field as a collection of moving point sources. Each \textit{Gaia} window records a one-dimensional projection of this field. Observations at different scan angles constrain the relative positions of the sources on the sky, while observations at different epochs constrain their relative motion.

In this system, the primary also moves about the barycenter of the inner binary. We first determine its orbit and measure the relative position of the two stars in the \textit{Euclid} image. We then analyze the \textit{Gaia} windows in two steps. In step~1, we measure the along-scan separation of the two stars in each selected transit without assuming a model for their relative motion. In step~2, we combine these separations with the \textit{Euclid} position and the orbit of the primary to determine the relative proper motion and parallax of the tertiary.

\subsection{The orbit of the primary}
\label{sec:primaryorbit}
We fit the orbit of the primary to account for its motion about the binary barycenter. Of the \Ntransits\ transits that pass our quality cuts, \nBlended\ are flagged as blended in the \textit{Gaia} epoch astrometry (\texttt{blended}). None of the positions from these transits enter the astrometric solution of either star. The remaining \fpeval{\Ntransits-\nBlended}\ transits provide the \fpeval{\nKept+\nCut}\ CCD positions used in the \textit{Gaia} astrometric solution for the primary. For the orbit fit we use positions from AF1--AF9. For the image fits we use the longer windows from AF2--AF9.

Even in unblended transits, light from the tertiary can bias the measured position of the primary when the two stellar profiles overlap. We therefore exclude transits with an along-scan separation below \minSepAlongScan\,mas, corresponding to about two samples. This removes two transits, comprising \nCut\ CCD positions. Using the remaining \nKept\ positions, we fit the twelve astrometric parameters and a correction to the color assumed by \textit{Gaia}. We also fit a common jitter added in quadrature to the reported uncertainties. Iterative rejection of outliers beyond $\orbitClipSigma\sigma$ removes \nOrbitClipped\ further positions. The final fit uses \nOrbitUsed\ positions from \nTransitsOrbit\ transits. The fitted jitter of $\orbitJitter\pm\orbitJitterErr$\,mas increases the median positional uncertainty by less than 10\% (Appendix~\ref{app:cut}).

The blended transits provide a test of both the orbital solution and our model of the \textit{Gaia} windows (Sect.~\ref{sec:step1}). At along-scan separations below \minSepAlongScan\,mas, modeling errors limit our ability to separate the light of the two stars. In the \nPrimaryTest\ blended transits above this threshold, we fit both stars in each averaged window and compare the recovered positions of the primary with the orbital predictions (Fig.~\ref{fig:scene}d, Appendix~\ref{app:blended}). None of these transits enter the orbital fit.

\subsection{The \textit{Euclid} position and flux ratio}
The \textit{Euclid} VIS image extends the time baseline by about five years. We construct a point-spread function from \nPsfStars\ nearby field stars and fit two point sources on a constant background. The fit gives the position of the tertiary relative to the primary and their flux ratio $\mathcal{S}_{\mathrm{VIS}}$. We estimate the uncertainties from \nInjection\ injection and recovery tests (Appendix~\ref{app:models}).

The \textit{Gaia} $G$ band extends farther into the blue than VIS, so a tertiary cooler than the primary has a smaller flux ratio in $G$ than in VIS. For tertiary temperatures of 2800--6500\,K, we expect a $G$-band flux ratio of $\expectedGFluxRatio$\,\% (Appendix~\ref{app:euclid}). We use this estimate to initialize the fit and to check its result. We impose no prior on the flux ratio.

\subsection[Step 1, the along-scan separations]{Step 1, the along-scan separations}
\label{sec:step1}
We project the catalog separation of the two stars onto each scan direction. Of the \Ntransits\ transits, we retain the \nTransitsFit\ with projected separations greater than \minSepAlongScan\,mas. At smaller separations the tertiary overlaps the core of the primary, where our model is least accurate. Each transit includes up to eight CCD crossings. We subtract the estimated background, measure the sample coordinates relative to the predicted position of the primary and average the windows sample by sample within each transit (Appendix~\ref{app:reduction}).

We have no independently calibrated line-spread function (LSF) for these windows. We therefore determine the LSF from the same transits used to measure the tertiary. With the predicted position of the primary as the origin, the projected position of the tertiary changes with scan angle. This variation helps distinguish the light of the tertiary from the wings of the primary. We fit one LSF per field of view and use it for both stars and all CCD strips (Appendix~\ref{app:lsf}). We model each averaged window as the sum of two copies of the LSF. The first is centered on the predicted position of the primary. The second is displaced by the along-scan separation $s_t$ and scaled by the $G$-band flux ratio $\mathcal{S}_G$. We fit the separation, primary flux and constant background level separately for each transit. We fit the two LSFs and a common flux ratio simultaneously with these parameters.

For each transit $t$, we denote the measured counts in sample $i$ of the averaged window by $W_{ti}$, the model prediction by $M_{ti}$ and the variance by $\sigma_{ti}^2$. We maximize the Gaussian likelihood
\begin{equation}
  -2\ln \mathcal{L}_1 = \sum_{t,i}
     \left[ \frac{\left(W_{ti} - M_{ti}\right)^2}{\sigma_{ti}^2} + \ln \sigma_{ti}^2 \right] .
  \label{eq:like}
\end{equation}
Here, $\sigma_{ti}$ is the uncertainty in the averaged counts, which we model as part of the fit. Photon and read noise alone underestimate the scatter, particularly where the intensity profile of the primary is steep. In these regions, even a small error in the width of the fitted LSF can change the predicted counts appreciably. We therefore include a constant noise floor and an additional term that depends on the primary flux and the local slope of the LSF. Both the photon noise and the width-dependent term depend on the predicted profile, so we retain $\ln\sigma_{ti}^2$ in Eq.~(\ref{eq:like}). Appendix~\ref{app:lsfnoise} describes the noise model in detail.

\subsection[Step 2, the relative motion]{Step 2, the relative motion}

We combine the along-scan separations from step~1 with the \textit{Euclid} position, accounting for the orbital motion of the primary at each epoch. Since both instruments measure the separation between the two stars, a common positional offset between their reference frames cancels.

A circular orbit at the projected separation would have a period of order a thousand years. We therefore neglect the curvature of the outer orbit over the observing interval and absorb its projected motion into the relative proper motion. The predicted along-scan separation is
\begin{equation}
  s_t = \left[ \boldsymbol{d}_E + \boldsymbol{\mu}\,(t - t_E)
       - \boldsymbol{O}(t) \right] \cdot \boldsymbol{n}_t
       + \Delta\varpi\,p_t .
  \label{eq:offset}
\end{equation}
Here $\boldsymbol{O}(t)$ is the orbital displacement of the primary from the binary barycenter and $\boldsymbol{n}_t$ is the unit vector along the scan. The five free astrometric parameters are the apparent offset $\boldsymbol{d}_E$ of the tertiary from the barycenter at the \textit{Euclid} epoch $t_E$, its relative proper motion $\boldsymbol{\mu}$ and the parallax difference $\Delta\varpi$ (tertiary minus binary). Since $\boldsymbol{d}_E$ already includes the parallactic displacement at $t_E$, the term $\Delta\varpi\,p_t$ accounts only for the change in this displacement along the scan.

We determine these parameters by maximizing the Gaussian likelihood
\begin{equation}
  -2\ln\mathcal{L}_2 =
  \boldsymbol{r}^{\mathrm{T}}\mathsf{C}^{-1}\boldsymbol{r}
  + \ln\det\mathsf{C},
  \label{eq:reml}
\end{equation}
up to an additive constant. The residual vector $\boldsymbol{r}$ contains the differences between the measured and predicted along-scan separations for the \nTransitsFit\ \textit{Gaia} transits, followed by the east and north residuals of the \textit{Euclid} position. We correct the measured \textit{Euclid} separation for the orbital displacement of the primary before comparing it with $\boldsymbol{d}_E$. We hold the orbital solution fixed, since its uncertainties are small compared with the measurement errors. The covariance matrix $\mathsf{C}$ accounts for the measurement uncertainties and the excess scatter in the \textit{Gaia} separations. Appendix~\ref{app:astrometry} describes the construction of the covariance matrix.

\subsection[Uncertainties and validation]{Uncertainties and validation}
The formal uncertainties of the \textit{Gaia} fits describe the precision under the adopted model. A single LSF per field of view cannot capture variations with stellar color or CCD strip \citep{Rowell2021}. These variations can bias the measured separations and flux ratio. We impose known changes in the relative proper motion and repeat both steps to measure how much of each change we recover. We also vary the transit selection, the LSF model and the noise model (Appendix~\ref{app:causes}).

As a visual check, we reconstruct an image of the pair by filtered back-projection of the averaged windows from all \Ntransits\ transits. We repeat the reconstruction after subtracting the model of the primary (Fig.~\ref{fig:scene}b,c). The tertiary appears at the position measured by \textit{Euclid}. We use these images for visualization only.
\section{Results}
\label{sec:results}
We find an orbital period of $\Pbin\pm\PbinErr$\,d, an eccentricity of $\eBin\pm\eBinErr$ and an angular semimajor axis of $\fpeval{round(\aZero,1)}\pm\fpeval{round(\aZeroErr,1)}$\,mas (Table~\ref{tab:main}). The positions recovered from the \nPrimaryTest\ blended transits excluded from the fit agree with the predicted orbit (Appendix~\ref{app:blended}). The orbital solution gives a parallax of $\plxOrbit\pm\plxOrbitErr$\,mas.

\textit{Gaia} DR4 parallaxes have a systematic zero-point offset \citep{Lindegren2026}. Although the correction is less certain for close pairs, we adopt the zero point of $\plxBiasZ$\,mas published for the primary's core astrometric solution (Appendix~\ref{app:orbit}). The corrected parallax of $\plxBiasPlxCorr\pm\plxOrbitErr$\,mas gives a mass function of $\plxBiasFmBest\,M_\odot$, compared with $\fMassBest\,M_\odot$ without the correction. The likelihood profile is asymmetric, with a $2\sigma$ lower limit of $\plxBiasFmLowTwoSigma\,M_\odot$ on the mass function. For a primary mass of $\massPrimaryAdopted\,M_\odot$, this implies $M_{\rm BH}\gtrsim\MbhBoundCorr\,M_\odot$.

\textit{Euclid} resolves the tertiary at a separation of $\fpeval{round(\sepTert/1000,2)}\arcsec$ from the primary (Fig.~\ref{fig:scene}a, Appendix~\ref{app:models}). We also see the tertiary in individual \textit{Gaia} transits (Fig.~\ref{fig:gaiadata}c) and at the same position in the reconstructed \textit{Gaia} image after subtracting the primary (Fig.~\ref{fig:scene}b,c). We measure the along-scan separation in \nTransitsFit\ transits with formal uncertainties of \placeErrMin--\placeErrMax\,mas. The scatter about the fitted motion requires an additional \placeJitter\,mas of jitter per transit (Table~\ref{tab:params}, Fig.~\ref{fig:places}). The proper motion of the tertiary relative to the binary barycenter is consistent with zero. It differs from the relative motion inferred from the \textit{Gaia} catalog by about $2.6\sigma$ (Fig.~\ref{fig:scene}f, Appendix~\ref{app:causes}).

\begin{table}[t]
  \caption{The two sources in \textit{Gaia} DR4, at the reference epoch 2017.5.}
  \label{tab:system}
  \centering
  \footnotesize
  \setlength{\tabcolsep}{3pt}
  \begin{tabular}{@{}lcc@{}}
    \hline\hline
    & Primary & Tertiary \\
    \hline
    $\alpha$ (ICRS) [deg]             & $\raPrimaryDeg$ & $\raTertiaryDeg$ \\
    $\delta$ (ICRS) [deg]             & $\decPrimaryDeg$ & $\decTertiaryDeg$ \\
    $G$ [mag]                         & \Gmag & \GmagTert \\
    $G_\mathrm{BP}-G_\mathrm{RP}$ & \bpRpPrimary & -- \\
    $\varpi$ [mas]                    & $\plxPrimaryCat$\,$\pm$\,\plxPrimaryCatErr & $\plxTertiaryCat$\,$\pm$\,\plxTertiaryCatErr \\
    $\mu_{\alpha*}$ [mas\,yr$^{-1}$]  & $\pmraPrimaryCat$\,$\pm$\,\pmraPrimaryCatErr & $\pmraTertiaryCat$\,$\pm$\,\pmraTertiaryCatErr \\
    $\mu_{\delta}$ [mas\,yr$^{-1}$]   & $\pmdecPrimaryCat$\,$\pm$\,\pmdecPrimaryCatErr & $\pmdecTertiaryCat$\,$\pm$\,\pmdecTertiaryCatErr \\
    Separation from the primary [mas] & -- & \sepCat \\
    Position angle [deg]              & -- & \paCat \\
    $\Delta G$ [mag]                  & -- & \dGcat \\
    $\boldsymbol{\mu}$ rel. to the barycenter [mas\,yr$^{-1}$] & -- & ($\muCatEast$, $\muCatNorth$) \\
    \texttt{unreliable\_astrometry}   & (empty) & true \\
    \texttt{unreliable\_g\_photometry} & false & true \\
    \hline
  \end{tabular}
  \tablefoot{The primary's catalog astrometry comes from the source environment pipeline (SEAPipe). Table~\ref{tab:main} gives our orbital solution. We subtract the fitted barycentric proper motion from the catalog proper motion of the tertiary to obtain the relative motion (East, North). The flag \texttt{unreliable\_astrometry} \citep{Hernandez2026} has no value for the
    primary. The catalog $G$ magnitude of the tertiary is based on a single observation.
  }
\end{table}

\begin{figure}
  \centering
  \includegraphics[width=\columnwidth]{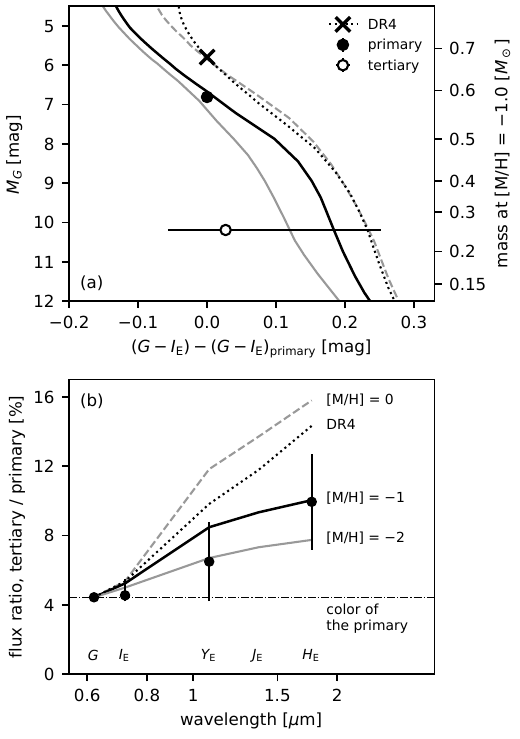}
  \caption{Photometry of the primary and tertiary compared with \isochroneAge\,Gyr main sequences. The gray dashed, black solid and gray solid lines show $[\mathrm{M/H}]=\MHGridMax$, $\MHReference$ and $\MHGridMin$, respectively, with the reddening from the dust map. The dotted line uses the DR4 catalog extinction and the grid metallicity closest to the catalog value. We compute the optical colors using BT-NextGen spectra \citep{Allard2012} and the extinction law of \citet{Gordon2023}. (a) The vertical axis gives the absolute $G$ magnitudes at the corrected parallax. The horizontal axis gives the difference in $G-I_E$ color relative to the primary. On each main sequence, we identify the primary by its observed $G_{\rm BP}-G_{\rm RP}$ color and adopt its predicted $G-I_E$ color as the origin. The cross marks the DR4 prediction for the primary. The right axis gives the stellar mass along the $[\mathrm{M/H}]=\MHReference$ sequence. The two stars share the same parallax uncertainty. (b) Flux ratios of the tertiary to the primary. Each sequence reproduces the measured $G$-band flux ratio and predicts the ratios in the \textit{Euclid} bands. The dash-dot line represents a companion with the color of the primary. The error bars show $1\sigma$ statistical uncertainties. The additional systematic uncertainty in VIS extends the error bars toward redder colors in (a) and larger flux ratios in (b) (Appendix~\ref{app:euclid}).}
  \label{fig:cmd}
\end{figure}

The tertiary has \fpeval{round(\qFit,1)}\% of the flux of the primary in $G$ and about \fpeval{round(\qEuclid-\qEuclidErr,0)}--\fpeval{round(\qEuclid+\qEuclidErrTotal,0)}\% in VIS (Table~\ref{tab:main}). The two stars therefore have similar $G-I_E$ colors. We compare their photometry with \isochroneAge\,Gyr PARSEC v1.2S main sequences of different metallicities \citep{Bressan2012}. We adopt $E(B-V)=\EBVMap$\,mag from the dust map of \citet{Schlegel1998}, recalibrated by \citet{Schlafly2011}. At its observed $G_{\rm BP}-G_{\rm RP}$ color, the primary lies well below the solar-metallicity sequence and close to the $[\mathrm{M/H}]=\MHReference$ sequence (Fig.~\ref{fig:cmd}a).

The tertiary provides a second check that is independent of the parallax. On each main sequence we select a primary with the observed color and a tertiary that reproduces the measured $G$-band flux ratio. The solar-metallicity sequence overpredicts the flux ratio in both near-infrared bands (Fig.~\ref{fig:cmd}b). A metal-poor main sequence with $[\mathrm{M/H}]\simeq\MHReference$ accounts for the photometry of both stars. The \textit{Gaia} XP spectrum of the primary independently supports this interpretation. The \href{https://zenodo.org/records/25065851}{\textit{All The Stars} catalog} (Ji et al., in prep.) gives $[\mathrm{M/H}]$ in the range \xpMetallicityRange\ and enhanced abundances of $\alpha$ elements.

The color of the tertiary also allows a more luminous background star. Its catalog parallax of $\plxTertiaryCat\pm\plxTertiaryCatErr$\,mas is consistent with zero, but \textit{Gaia} flags its astrometry as unreliable (Table~\ref{tab:system}). We do not use the SEAPipe parallax of the tertiary because the formal uncertainties for close secondary sources can be underestimated \citep[Sect.~4.2.2]{Harrison2026}. Our relative parallax of $\relPlx\pm\relPlxErr$\,mas is consistent with a common distance but constrains it only weakly. The common proper motion of the two stars along an unusual Galactic trajectory provides stronger evidence for an association (Sects.~\ref{sec:galactic} and~\ref{sec:bound}).

\begin{table}[t]
  \caption{Fitted and derived properties of the triple.}
  \label{tab:main}
  \centering
  \renewcommand{\arraystretch}{1.08}
  \begin{tabular*}{\columnwidth}{@{\extracolsep{\fill}}lcc@{}}
    \hline\hline
    Parameter & Value & Unit \\
    \hline
    \multicolumn{3}{@{}l}{\textit{Barycentric astrometry}} \\
    $\mu_{\alpha*}$         & $\orbPmra\pm\orbPmraErr$ & mas\,yr$^{-1}$ \\
    $\mu_{\delta}$          & $\orbPmdec\pm\orbPmdecErr$ & mas\,yr$^{-1}$ \\
    $\varpi$                & $\plxBiasPlxCorr\pm\plxOrbitErr$ & mas \\
    \hline
    \multicolumn{3}{@{}l}{\textit{Inner orbit}} \\
    $a_0$                   & $\fpeval{round(\aZero,1)}\pm\fpeval{round(\aZeroErr,1)}$ & mas \\
    $i$                     & $\incl\pm\inclErr$ & deg \\
    $\omega$                & $\omegaPeri\pm\omegaPeriErr$ & deg \\
    $\Omega$                & $\OmegaNode\pm\OmegaNodeErr$ & deg \\
    $P$                     & $\Pbin\pm\PbinErr$ & d \\
    $e$                     & $\eBin\pm\eBinErr$ & \\
    $T_\mathrm{p}$          & $\orbTp\pm\orbTpErr$ & MJD \\
    $f(M)$                  & $\plxBiasFmBest\pm\plxBiasFmErr$ & M$_\odot$ \\
    $M_{\rm BH}$ ($2\sigma$ lower limit) & $\MbhBoundCorr$ & M$_\odot$ \\
    \hline
    \multicolumn{3}{@{}l}{\textit{Tertiary}} \\
    $d_{E,\mathrm{East}}$   & \dEast\ $\pm$ \dEastErr   & mas \\
    $d_{E,\mathrm{North}}$  & \dNorth\ $\pm$ \dNorthErr & mas \\
    $\mu_\mathrm{East}$     & \muEast\ $\pm$ \muEastErr   & mas\,yr$^{-1}$ \\
    $\mu_\mathrm{North}$    & \muNorth\ $\pm$ \muNorthErr & mas\,yr$^{-1}$ \\
    $\mathcal{S}_G$                     & \qFit\ $\pm$ \qFitErr & \% \\
    $\Delta\varpi$          & \relPlx\ $\pm$ \relPlxErr & mas \\
    $\mathcal{S}_{\mathrm{VIS}}$ (\textit{Euclid}) & $\qEuclid^{+\qEuclidErrTotal}_{-\qEuclidErr}$ & \% \\[3pt]
    $\Delta(G - I_E)$       & $\colourDiffMeasured^{+\colourDiffMeasuredErrTotal}_{-\colourDiffMeasuredErr}$ & mag \\[3pt]
    \hline
    \multicolumn{3}{@{}l}{\textit{Absolute magnitudes}} \\
    Primary, $M_G$ & $\MGPrimaryCorr\pm\MGPrimaryErrCorr$ & mag \\
    Tertiary, $M_G$ & $\MGTertiaryCorr\pm\MGTertiaryErrCorr$ & mag \\
    \hline
    \multicolumn{3}{@{}l}{\textit{Physical scales}} \\
    Photocenter, $a_0$ & $\aPhotAUCorr\pm\aPhotAUCorrErr$ & au \\
    Inner binary, relative $a$ & $\aRelMasCorr\pm\aRelMasCorrErr$ & mas \\
    & $\aRelAUCorr\pm\aRelAUCorrErr$ & au \\
    Tertiary, projected separation & $\sepCat$ & mas \\
    & $\sepAUCorr\pm\sepAUCorrErr$ & au \\
    \hline
  \end{tabular*}
  \tablefoot{The barycentric parallax includes the zero-point correction. The quoted orbital uncertainties are formal and symmetric. The likelihood profiles of the period, eccentricity and mass function are asymmetric. We derive the lower mass limit from the profile likelihood (Appendix~\ref{app:orbit}). The position $\boldsymbol{d}_E$ at the \textit{Euclid} epoch, proper motion and parallax of the tertiary are relative to the binary barycenter. The flux ratios and color difference are relative to the primary. The upper errors on $\mathcal{S}_{\mathrm{VIS}}$ and $\Delta(G-I_E)$ include a systematic uncertainty of \qEuclidSys\ percentage points in $\mathcal{S}_{\mathrm{VIS}}$ (Appendix~\ref{app:euclid}). Both absolute magnitudes include extinction and share the same parallax uncertainty. We use the primary's catalog $G$ magnitude and the measured $G$-band flux ratio. We adopt a $\massPrimaryAdopted\,M_\odot$ primary for the relative semimajor axis and the black-hole mass limit. The projected separation refers to the \textit{Gaia} catalog epoch (2017.5).}
\end{table}
\section{Discussion}
\label{sec:discussion}

\subsection{Galactic motion}
\label{sec:galactic}

The low metallicity and enhanced abundance of $\alpha$ elements place the primary near the chemical boundary between the thick disk and the halo.

The proper motion and corrected parallax of the binary imply a transverse velocity of about \galVtanCorr\,km\,s$^{-1}$ relative to the Sun. The systemic radial velocity is unknown. The system lies about $\galLatAbs^\circ$ below the Galactic plane, in a direction nearly opposite to Galactic rotation. A radial velocity toward the Sun therefore increases the rotation speed of the system and its upward velocity by nearly equal amounts. Given the observed transverse motion,\footnote{We adopt a Galactocentric distance of \galRsun\,kpc for the Sun \citep{BlandHawthorn2016}, a local circular speed of \galVc\,km\,s$^{-1}$ \citep{Schonrich2012,BlandHawthorn2016} and the solar peculiar motion of \citet{Schonrich2010}. We take the distance to the binary to be the inverse of its corrected orbital parallax.} the system cannot simultaneously have substantial prograde rotation and a small vertical velocity.

Even a Galactic rotation speed of \galVphiRef\,km\,s$^{-1}$ requires an upward velocity of about \galSpeedRounded{\galVzRefCorr}\,km\,s$^{-1}$. Moreover, for systemic radial velocities between $-\galRVMax$ and $+\galRVMax$\,km\,s$^{-1}$, the system moves toward the Galactic center at approximately \galSpeedRounded{\vInwardMinCorr}--\galSpeedRounded{\vInwardMaxCorr}\,km\,s$^{-1}$. At the adopted distance, the speed of the binary in the Galactic rest frame exceeds 200\,km\,s$^{-1}$ for any systemic radial velocity. This conclusion holds with or without the parallax zero-point correction (Appendix~\ref{app:orbit}). Both the chemical composition and the Galactic motion of the system are consistent with a halo population.

\subsection{Is the tertiary bound?}
\label{sec:bound}
The tertiary shares the unusual motion of the binary. The uncertainty in each component of the relative motion is about \muRelPrecision\% of the binary's total proper motion (Table~\ref{tab:main}). Our relative parallax is consistent with zero but too uncertain to rule out the difference suggested by SEAPipe (Sect.~\ref{sec:results}). The tertiary's colors agree with those of a low-mass star at the primary's distance and metallicity (Fig.~\ref{fig:cmd}).

In the \textit{Euclid} Q1 MER catalog we count \Nbright\ sources at least as bright as the tertiary in VIS (\areaBright\,deg$^2$, $2\arcsec$ to $6\arcmin$ from the primary). We set the boundary $148\arcsec$ east of the primary, $5\arcsec$ beyond the easternmost source. The probability of a chance alignment within $\fpeval{round(\sepAlign,2)}\arcsec$ is $P=\chanceAlign$ \citep[Eq.~1]{Nagarajan2026}, an upper limit for stars since the count includes galaxies.

The common proper motion, small separation and colors strongly favor a physical association. For illustration, we adopt the $2\sigma$ lower limit of $\MbhBoundCorr\,M_\odot$ for the black hole and $\massPrimaryAdopted\,M_\odot$ for the primary. We neglect the tertiary's mass. At the projected separation of $\sepAUCorr$\,au, the escape speed is about $\fpeval{round(\vEscBoundCorr,0)}$\,km\,s$^{-1}$ or $\muBoundMaxCorr$\,mas\,yr$^{-1}$ (Fig.~\ref{fig:scene}f). Our best-fitting relative motion of $\muRelTotal$\,mas\,yr$^{-1}$ falls below this limit. The unknown line-of-sight separation and velocity leave the binding energy undetermined.

\subsection{Architecture and origin}
\label{sec:origin}

The \textit{Gaia} observations span slightly more than one orbital period. The best-fitting periastron passage falls in a gap of about 100\,d in the observations used for the fit (Fig.~\ref{fig:orbit}). The period is well constrained, $P=\Pbin_{-\fpeval{\Pbin-\PbinLow}}^{+\fpeval{\PbinHigh-\Pbin}}\,\mathrm{d}$ at $1\sigma$. We find $e\gtrsim\eBinLow$ at $1\sigma$, but orbits with higher eccentricities and larger angular semimajor axes reproduce the observations nearly as well (Fig.~\ref{fig:orbit_corner}). Since the mass function scales as $a_0^3$, the uncertainty in the size of the orbit allows a wide range of high masses. For a $\massPrimaryAdopted\,M_\odot$ primary, the \textit{Gaia} astrometry alone gives a $2\sigma$ lower limit of $\MbhBoundCorr\,M_\odot$ on the black-hole mass (Appendix~\ref{app:orbit}).

El-Badry et al. (in prep.) extend the time baseline with additional astrometry from DECam, \textit{Euclid} and Rubin. The orbital periods, eccentricities and angular semimajor axes agree within $1\sigma$ despite the shorter \textit{Gaia} baseline. Our larger best-fitting semimajor axis implies a higher black-hole mass. The two analyses also differ in their treatment of blending. We exclude observations at small along-scan separations, whereas El-Badry et al. model the displacement of the primary due to the tertiary. The extent to which this displacement can be distinguished from orbital motion depends on the distribution of scan angles and observing epochs.

The high black-hole mass, low metallicity of the luminous companion and halo-like kinematics recall \textit{Gaia} BH3 \citep{GaiaCollaboration2024BH3}. The mass hierarchy is extreme. On the $[\mathrm{M/H}]=\MHReference$ sequence in Fig.~\ref{fig:cmd}, the primary's color and the $G$-band flux ratio imply masses of about $\fpeval{round(\massPrimaryRef,1)}$ and $\massTertiaryRef\,M_\odot$ for the primary and tertiary, respectively. Increasing the assumed primary mass from $\massPrimaryAdopted$ to $1\,M_\odot$ raises the best-fitting black-hole mass from $\MbhBestCorr$ to $\MbhBestCorrPrimaryOne\,M_\odot$.

The best-fitting inner orbit has a relative semimajor axis of $\aRelAUCorr$\,au and a periastron distance of about $\fpeval{round(\aRelAUCorr*(1-\eBin),1)}$\,au. The tertiary lies at a projected separation of about \fpeval{round(\sepAUCorr,-1)}\,au, roughly \ratioOuterInnerCorr\ times the inner semimajor axis. The circular speed at this separation is of order \fpeval{round(\vOrbTertCorr,-1)}\,km\,s$^{-1}$. The recoil of the inner binary during black-hole formation acts as a kick on the outer orbit \citep{Pijloo2012,LuNaoz2019}. If the tertiary was already bound at a comparable separation, its survival favors a small recoil \citep[see also][]{Burdge2024,Shariat2025}. A natal kick that raised the eccentricity of an initially circular inner orbit to $e\simeq\fpeval{round(\eBin,2)}$ might also have unbound the tertiary \citep{LuNaoz2019}.

The high eccentricity of the inner binary may have been present before the collapse or developed later through Kozai--Lidov cycles driven by the tertiary \citep[e.g.,][]{Shariat2025}. Assessing whether these interactions can account for the observed eccentricity requires a more detailed dynamical analysis, including the effects of relativistic precession \citep{Anderson2017}.
The tertiary may also have joined the system after the black hole formed, through dynamical capture in a star cluster \citep{Tanikawa2026}. In this case, its presence would place no direct constraint on the natal kick.

We know of no calculation that predicts how often a binary like ours retains a tertiary from birth. In the models of primordial triples by \citet{GenerozovPerets2024}, none of the black-hole binaries with periods below 1300\,d retained a tertiary. In an open cluster simulation, a $21\,M_\odot$ black hole captured two stars and formed a triple with an eccentric inner orbit of 830\,d \citep{Tanikawa2024}. In a larger set of cluster simulations, about 20\% of the binaries resembling those discovered by \textit{Gaia} had a tertiary \citep{Tanikawa2026}. The tertiary masses peaked near $1\,M_\odot$, well above our estimate, and the outer apocenter distances near $10^4$\,au. A cluster origin is plausible, but the presence of a tertiary alone does not establish it.

For comparison, the tertiary in V404~Cyg lies at a projected separation of about 3500\,au, and its survival led \citet{Burdge2024} to infer a natal kick below about 5\,km\,s$^{-1}$. Our tertiary lies nearly an order of magnitude closer in projection and orbits a more massive binary, with an escape speed of about \fpeval{round(\vEscBoundCorr,0)}\,km\,s$^{-1}$ at the projected separation (Sect.~\ref{sec:bound}). Its survival therefore places a less stringent constraint on the recoil of the inner binary. While the tertiary in V404~Cyg shares both the proper motion and the radial velocity of the binary, we currently lack a radial velocity comparison for our pair. A similar comparison remains inconclusive for the possible tertiary to the dormant black-hole candidate \textit{Gaia}-BHOI-074, at a projected separation of about 9700\,au \citep{Guo2026}.

\subsection{Limitations and prospects}
\label{sec:robust}

The tertiary has only $\fpeval{round(\qFit,1)}\%$ of the primary flux in $G$. With a single LSF per field of view, we recover its relative position in \textit{Gaia} transits with along-scan separations above \minSepAlongScan\,mas, about two along-scan samples. At smaller separations, the measurements become increasingly sensitive to the adopted profile of the primary (Appendix~\ref{app:windowfit}).

We calibrate the LSF using the observations of the system itself, averaging over CCD strips and rows. This approximation neglects variations across the focal plane and the dependence of the LSF on stellar color. In this system, the range of scan angles provides enough well-separated observations to measure the relative motion. For closer pairs, the two sources may overlap in every transit. For fainter companions, even small errors in the profile of the primary can exceed the signal of the companion. A publicly available calibration of the LSF for individual CCDs, including its dependence on stellar color, could extend this analysis to smaller angular separations and larger contrasts.

The search for tertiary companions by \citet{Tanikawa2026} relies on the catalog astrometry of individually resolved sources. Their most promising candidate, around \textit{Gaia} BH7, lies about $4\arcsec$ from the binary, well outside the windows used here. Our approach complements such searches by probing smaller angular separations, where blending can compromise the catalog astrometry. A systematic analysis of the epoch images of known dormant black-hole binaries could reveal a population of closer tertiaries missed by catalog searches.

The system lies in the \textit{Euclid} Deep Field South, which is also a Deep Drilling Field of the Vera C. Rubin Observatory. Repeated observations by both facilities will extend the astrometric time baseline and further constrain the inner orbit. Astrometric and spectroscopic observations near the next periastron passage will be particularly valuable for constraining the eccentricity and the black-hole mass. Additional resolved \textit{Euclid} images and the longer time baseline of \textit{Gaia} DR5 will improve the measurement of the relative motion. Comparing the radial velocity of the tertiary with the systemic velocity of the binary would provide a further test of their association.

\subsection{Summary and conclusions}
\label{sec:conclusions}

We identify a likely bound tertiary to a dormant black-hole binary in the Galactic halo. The tertiary lies at a projected separation of about \fpeval{round(\sepAUCorr,-1)}\,au and shares the unusual proper motion of the inner binary. Its photometry is consistent with a low-mass, metal-poor companion. The high black-hole mass, low metallicity and halo-like kinematics of the system recall \textit{Gaia} BH3. If the tertiary was already bound at a comparable separation when the black hole formed, its survival favors a small recoil of the inner binary.

Using publicly available \textit{Gaia} DR4 data alone, we obtain an orbital solution in good agreement with that of El-Badry et al. (in prep.), who extend the time baseline with additional ground- and space-based astrometry. The different treatments of blending may contribute to the differences in the inferred black-hole mass. Both solutions imply a massive black hole. Our orbital fit gives a $2\sigma$ lower limit of $\MbhBoundCorr\,M_\odot$ on its mass. Despite the blending of the two stars, the \textit{Gaia} epoch images allow us to measure the relative motion of a companion about 3.4 magnitudes fainter than the primary at a separation of only \fpeval{round(\sepTert/1000,2)}\arcsec. This measurement demonstrates that close companions with unreliable catalog astrometry can be studied directly using the individual \textit{Gaia} observations.

\section*{Data availability}
We obtained the \textit{Gaia} DR4 catalog entries, epoch astrometry and epoch images from the \href{https://gea.esac.esa.int/archive/}{\textit{Gaia} Archive} using the source identifiers in Sect.~\ref{sec:data}. The NASA/IPAC Infrared Science Archive (IRSA) provides the \textit{Euclid} Q1 \href{https://doi.org/10.26131/IRSA601}{VIS mosaic} and \href{https://doi.org/10.26131/IRSA602}{MER catalog} and the DR1 \href{https://doi.org/10.26131/IRSA681}{VIS} and \href{https://doi.org/10.26131/IRSA682}{NISP} stacked images \citep{EuclidCollaboration2026Q1,EuclidCollaboration2026VISDR1,EuclidCollaboration2026NIRDR1}. The \href{https://zenodo.org/records/25065851}{\textit{All The Stars} catalog} (Ji et al., in prep.) gives the stellar parameters of the primary from its \textit{Gaia} XP spectrum. The supplementary file \texttt{orbit\_parameters.csv} lists the fitted astrometric and orbital parameters and their formal uncertainties.

The packages \href{https://github.com/saharsh1/scanlib}{\texttt{scanlib}} and \href{https://github.com/saharsh1/orblet}{\texttt{orblet}} are available on GitHub.

\begin{acknowledgements}
We thank Alexander Ji and Vedant Chandra for providing the stellar parameters of the primary. S.S. thanks Tomer Shenar for insights and comments. S.S., H.-W.R., J.L., J.M.-H. and B.P. acknowledge support from the European Research Council for the ERC Advanced Grant 101054731. This work has made use of data from the European Space Agency (ESA) mission \textit{Gaia} (\url{https://www.cosmos.esa.int/gaia}), processed by the \textit{Gaia} Data Processing and Analysis Consortium (DPAC, \url{https://www.cosmos.esa.int/web/gaia/dpac/consortium}). Funding for the DPAC has been provided by national institutions, in particular the institutions participating in the \textit{Gaia} Multilateral Agreement. This work has made use of the Euclid Q1 data from the \textit{Euclid} mission of the European Space Agency (ESA), 2025, \url{https://doi.org/10.57780/esa-2853f3b}. This work has made use of the Euclid DR1 data from the \textit{Euclid} mission of the European Space Agency (ESA), 2026, \url{https://doi.org/10.57780/esa-d079c51}. This research used the NASA/IPAC Infrared Science Archive, funded by NASA and operated by the California Institute of Technology. We also used the theoretical spectra and Filter Profile Service of the \href{https://svo.cab.inta-csic.es/}{Spanish Virtual Observatory}.
\end{acknowledgements}

\bibliographystyle{aa-links}
\bibliography{refs}

\begin{appendix}
\nolinenumbers
\section[Gaia windows and the line-spread function]{\textit{Gaia} windows and the line-spread~function}
\label{app:reduction}

\subsection{Window selection and averaging}
In strips AF2--AF9, each CCD crossing of the primary produces a one-dimensional window of \nSampAL\ along-scan samples. Each sample contains the counts from \nPixAC\ pixels across the scan and spans 58.9\,mas along the scan. The full window therefore spans about 710\,mas \citep{GaiaCollaboration2016,Hernandez2026}. We select windows with a known scan angle and a reported position. We require a sample spacing within 0.1\,mas of the nominal value and a window center within 300\,mas of the reference position. We use the \textit{Gaia} acquisition flags to exclude missing windows, windows at CCD edges or with missing samples, and those flagged for charge injection or attitude-control updates. We also exclude windows with unreadable acquisition or gate flags. For unblended transits, we retain only crossings used in the \textit{Gaia} astrometric solution. These selections leave \Ntransits\ transits.

We determine the center of each window from the coordinate of its first sample and the reported sample spacing \citep[Eq.~51]{Hernandez2026}. The spacing varies slightly between crossings. We adopt the median spacing of all selected crossings while keeping each window center fixed. This changes the sample coordinates by less than 0.02\,mas and requires no interpolation of the counts. We express the coordinates relative to the predicted position of the primary (Appendix~\ref{app:cut}).

\textit{Gaia} subtracts the electronic bias but leaves the background and dark signal in the reported counts \citep{Hernandez2026}. For each CCD crossing, we convert the reported background rate to electrons per sample assuming an exposure time of 4.42\,s and 12 pixels per sample. We subtract this background from the counts but retain its contribution to the photon noise. For each transit, we average the counts at each sample index over the retained CCD crossings (Fig.~\ref{fig:gaiadata}c). In the subsequent fit, we allow for a constant residual background $b_t$ in each averaged window (Appendix~\ref{app:windowfit}).

In \nTertTransits\ transits, \textit{Gaia} reports separate positions for both stars. As a check on the scan geometry, we compare the weighted mean along-scan separation in each transit with the \textit{Euclid} separation projected onto the scan direction. The rms difference is \placeScatterEuclidRms\,mas without correcting for the orbital motion of the primary or the relative motion of the two stars between epochs. We do not use these separations as additional constraints because they come from the same images we fit.

\subsection[The effective line-spread function]{The effective line-spread function}
\label{app:lsf}
The \textit{Gaia} line-spread function (LSF) varies across the focal plane and depends on the spectrum of the source (see the \href{https://gea.esac.esa.int/archive/documentation/GDR3/Data_processing/chap_cu3pre/sec_cu3pre_cali/ssec_cu3pre_cali_psflsf.html}{\textit{Gaia} DR3 calibration model}). We lack an independent LSF calibration for the individual CCDs in these observations. We therefore determine an effective LSF for each field of view from the observations of the system itself. We average the CCD windows within each transit (Appendix~\ref{app:reduction}.1) and fit a common profile across all CCD strips and rows in each field of view. We use the same profile for both stars because the tertiary is too faint to constrain a separate LSF. Appendix~\ref{app:lsfnoise} describes how we account for the resulting scatter.

The LSF $L_g(x)$ gives the fraction of a star's flux in a sample centered at an along-scan offset $x$ from the star in field of view $g$. We model the core of the LSF with cubic B-splines and the wings with an inverse-square law. The wings of both stars contribute to the observed windows. When the tertiary lies near one end of a window, samples at the opposite end can lie as far as 740\,mas from it.

For the core, we use cubic B-spline basis functions $B_k(x)$, evaluated with SciPy \citep{Virtanen2020}. The knots are spaced by \kernelSpacing\,mas between $-200$ and $+200$\,mas. This spacing is slightly smaller than the optical sampling interval $\lambda/(2D)=46$\,mas for $D=1.45$\,m and $\lambda=650$\,nm. Each end knot has multiplicity four, giving a clamped spline with 13 basis functions. We fix the first two and last two coefficients to zero so that the spline and its first derivative vanish at both ends. We set the spline to zero outside this interval.

The inverse-square wings approximate the diffraction pattern of a rectangular aperture. We define a template $T_+(x)$ that vanishes for $x\leq160$\,mas and follows $(200\,\mathrm{mas}/x)^2$ for $x\geq200$\,mas. A cubic polynomial joins the two branches and matches their values and slopes at both ends. We define the opposite wing by $T_-(x)=T_+(-x)$ and fit the two nonnegative amplitudes independently. The full LSF is
\begin{equation}
  L_g(x) = \sum_k a_{gk} B_k(x) + \beta_{g-} T_-(x) + \beta_{g+} T_+(x) .
  \label{eq:gaia_lsf}
\end{equation}

We normalize the integral of $L_g(x)$ to the width of one sample. This determines one spline coefficient and leaves ten free parameters per field of view, eight spline coefficients and two wing amplitudes. We fit these parameters jointly with the along-scan separations, the primary fluxes and the flux ratio (Appendix~\ref{app:windowfit}). Table~\ref{tab:lsf} lists the fitted coefficients. We test alternative knot spacings of 30 and 50\,mas in Appendix~\ref{app:causes}.

Figure~\ref{fig:lsf} shows the two fitted profiles. The wings contain 8.4\% and 12.1\% of the total flux beyond $|x|=200$\,mas in the preceding and following fields of view, respectively. These fractions include the extrapolation of the model beyond the observed windows.

\begin{table}
  \caption{Coefficients of the line-spread functions fitted in step~1 (Eq.~\ref{eq:gaia_lsf}).}
  \label{tab:lsf}
  \centering
  \footnotesize
  \begin{tabular}{@{}rrcc@{}}
    \hline\hline
    $k$ & Center [mas] & Preceding & Following \\
    \hline
0 & $-200$ & 0 (held) & 0 (held) \\
1 & $-187$ & 0 (held) & 0 (held) \\
2 & $-160$ & $0.0227\pm0.0015$ & $0.0695\pm0.0024$ \\
3 & $-120$ & $0.0128\pm0.0026$ & $0.0355\pm0.0027$ \\
4 & $-80$ & $0.0659\pm0.0050$ & $0.0800\pm0.0060$ \\
5 & $-40$ & $0.2960\pm0.0055$ & $0.2185\pm0.0081$ \\
6 & $+0$ & $0.5425\pm0.0065$ & $0.5204\pm0.0094$ \\
7 & $+40$ & $0.2723\pm0.0055$ & $0.2762\pm0.0067$ \\
8 & $+80$ & $0.0729\pm0.0043$ & $0.0700\pm0.0051$ \\
9 & $+120$ & $0.0272\pm0.0021$ & $0.0082\pm0.0030$ \\
10 & $+160$ & $0.0404\pm0.0016$ & $0.0204\pm0.0018$ \\
11 & $+187$ & 0 (held) & 0 (held) \\
12 & $+200$ & 0 (held) & 0 (held) \\
$\beta_{-}$ & \dots & $0.0098\pm0.0006$ & $0.0214\pm0.0008$ \\
$\beta_{+}$ & \dots & $0.0148\pm0.0007$ & $0.0142\pm0.0006$ \\
    \hline
  \end{tabular}
  \tablefoot{The coefficients are dimensionless and the uncertainties are formal. The center of each basis function is the mean of its three inner knots. The normalization determines the coefficient at $k=8$. We derive its uncertainty from the covariance of the fitted coefficients. The last two rows give the wing amplitudes.}
\end{table}

\begin{figure}
  \centering
  \includegraphics[width=\columnwidth]{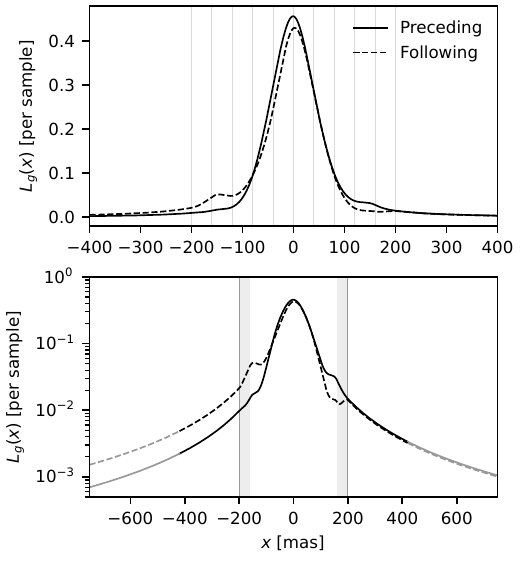}
  \caption{Line-spread functions fitted in step~1 for the preceding (solid) and following (dashed) fields of view. The upper and lower panels show the profiles on linear and logarithmic scales, respectively. The vertical lines in the upper panel mark the spline knots.}
  \label{fig:lsf}
\end{figure}

\subsection[Noise and modeling uncertainties]{Noise and modeling uncertainties}
\label{app:lsfnoise}
The effective LSF describes the average stellar profile in each field of view. Individual CCDs have different profiles, and the set of CCDs contributing to the averaged window varies between transits. We therefore expect departures from the model even in the absence of photon and read noise. These departures matter particularly for the tertiary, which contributes only about 4\% of the flux of the primary.

We write the variance of sample $i$ in the averaged window of transit $t$ as the sum of three terms,
\begin{equation}
  \sigma_{ti}^2 = \sigma_{\mathrm{stat},ti}^2 + \sigma_0^2 + \sigma_{\mathrm{LSF},ti}^2 .
  \label{eq:variance}
\end{equation}
The first term includes photon noise from the source and background and the read noise of the detector. We calculate it from the predicted counts and the noise estimates for the individual CCD crossings. Averaging over $n$ independent crossings reduces the mean variance per crossing by a factor of $n$.\footnote{We add the predicted counts in electrons to the mean variance per crossing from the background and read noise and divide the sum by the number of crossings contributing to the sample. We set negative predicted counts to zero when calculating the photon noise.}

The second term is a constant noise floor. The third accounts for excess scatter on the flanks of the primary. To first order, a small fractional change in the width of the profile changes its shape in proportion to $xL'_g(x)$, apart from a change in normalization. We model the corresponding standard deviation as
\begin{equation}
  \sigma_{\mathrm{LSF},ti} =
    \underbrace{\epsilon_w}_{\text{global}}\,
    \underbrace{f_t}_{\text{per transit}}\,
    \underbrace{|E_{ti}|}_{\text{per sample}} .
  \label{eq:flank}
\end{equation}
Here $f_t$ is the flux of the primary in transit $t$. We use the same profile $L_g$ for all transits in field of view $g$, but each sample probes a different part of the profile. For sample $i$ of transit $t$, we evaluate $xL'_g(x)$ at the offset $x$ from the primary in each contributing CCD crossing. The mean of these values is $E_{ti}$.

We fit a single noise floor $\sigma_0$ and a single amplitude $\epsilon_w$ for all transits and both fields of view. In the window likelihood, we treat the modeling errors in different averaged samples as independent. We obtain $\sigma_0=\noiseFloor\pm\noiseFloorErr$ electrons and $\epsilon_w=(\noiseFlank\pm\noiseFlankErr)$\%.

\begin{figure*}
  \centering
  \includegraphics[width=\textwidth]{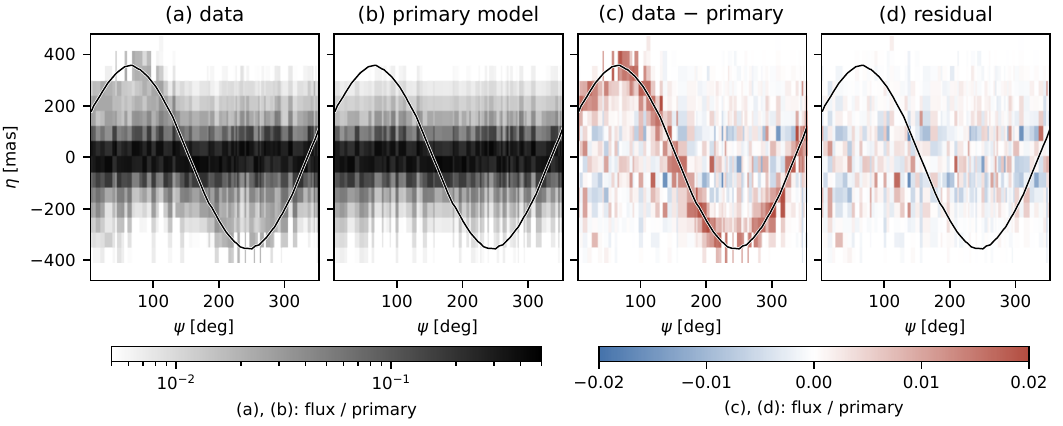}
  \caption{Averaged \textit{Gaia} windows for all \Ntransits\ transits, ordered by scan angle. Each column shows one transit. Each cell spans one along-scan sample (58.9\,mas). (a) Observed counts after subtraction of the fitted residual background, normalized by the fitted primary flux for that transit. (b) Model of the primary averaged over the same CCD crossings. (c) Data minus the primary model. (d) Residuals after subtracting both stars. The line shows the predicted along-scan separation of the tertiary. For the \nTransitsClose\ close transits excluded from the fit, we fix the separation to this prediction and solve only for the primary flux and background. Panels (a) and (b) share a logarithmic scale, and panels (c) and (d) share a linear scale.}
  \label{fig:residuals}
\end{figure*}

For the \nTransitsFit\ transits used in the fit, Fig.~\ref{fig:residuals}d shows the residuals of the averaged windows used in $\mathcal{L}_1$. We divide each residual by the fitted primary flux for display. We obtain $\chi^2=\chiSqWindows$ for \nSamplesFit\ averaged samples. The mean contribution to $\chi^2$ per sample is \chiSqShoulder\ between 90 and 150\,mas from the primary and about 0.4 beyond 300\,mas. The noise model therefore underestimates the scatter near the flanks of the primary and overestimates it farther out.

We propagate the uncertainties in the fitted LSF coefficients into the uncertainties and correlations of the measured separations (Appendix~\ref{app:windowfit}). The additional noise terms describe scatter about the fitted profiles. Systematic differences between the true and adopted profiles can still bias the measured separations and flux ratio. We test the sensitivity of the relative astrometry to the adopted model in Appendix~\ref{app:causes}.

\section{The orbit of the primary}
\label{app:orbitsec}

\subsection{The astrometric orbit}
\label{app:cut}
We fit the individual along-scan positions of the primary reported by \textit{Gaia}. To reduce the effect of blending, we exclude the \nCut\ positions from the two unblended transits with projected separations below \minSepAlongScan\,mas (Sect.~\ref{sec:primaryorbit}). Five parameters describe the motion of the binary barycenter and seven describe the orbit of the primary. The latter are the period $P$, the eccentricity $e$, the time of periastron $T_\mathrm{p}$ and the four Thiele--Innes constants $A$, $B$, $F$ and $G$.

The measured position of a source on the \textit{Gaia} focal plane depends on its color. For the primary, \textit{Gaia} adopted the default effective wavenumber of $\nu_0=\orbNuEffAssumed\,\mathrm{\mu m}^{-1}$ in all transits. We fit the difference $d=\nu-\nu_0$ between the effective wavenumber of the primary and the adopted value. For each CCD crossing $i$, we correct the reported along-scan position $x_i$ according to
\begin{equation}
  x_i^{\mathrm{corr}} = x_i + c_i d,
  \label{eq:chromaticity}
\end{equation}
where $c_i$ is the color factor reported by \textit{Gaia} for that crossing. Following \citet[Sect.~2.3]{Hernandez2026}, we adopt a Gaussian prior on $d$ centered on zero with a standard deviation of $\sigma_d=\orbColorPrior\,\mathrm{\mu m}^{-1}$.

We add a common jitter $\sigma_\mathrm{o}$ in quadrature to the positional uncertainties $\sigma_i$ reported by \textit{Gaia}. We treat the individual CCD measurements as independent. The Gaussian log likelihood of the orbit is given, up to an additive constant, by
\begin{equation}
  -2\ln\mathcal{L}_{\mathrm{orb}} =
  \sum_i \left[
    \frac{(x_i^{\mathrm{corr}}-m_i)^2}{\sigma_i^2+\sigma_\mathrm{o}^2}
    + \ln(\sigma_i^2+\sigma_\mathrm{o}^2)
  \right],
  \label{eq:orbital_likelihood}
\end{equation}
where $m_i$ is the predicted along-scan position of the primary. We include the Gaussian prior on $d$ by adding $(d/\sigma_d)^2$ to this expression.

\begin{figure}
  \centering
  \includegraphics[width=\columnwidth]{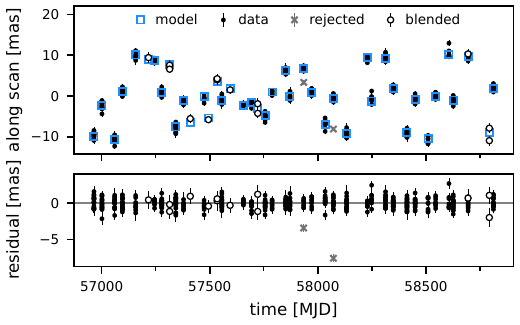}
  \caption{Along-scan orbit of the primary after subtraction of the barycentric motion and parallax (top) and residuals (bottom). Blue squares show the model and filled circles the \textit{Gaia} data used in the fit. The uncertainties include the fitted jitter. Gray crosses mark the two rejected positions. Open circles show the \nPrimaryTest\ blended transits with their formal errors. We use these transits only to test the orbit. We omit the \nCut\ positions excluded by the separation cut.}
  \label{fig:orbit}
\end{figure}

An initial search over period, eccentricity and time of periastron provides the starting orbit. At each trial value of the jitter, we fit all thirteen parameters by nonlinear least squares using a trust-region algorithm. We select the jitter that minimizes the full expression, including the logarithmic term in Eq.~(\ref{eq:orbital_likelihood}) and the color prior. We iteratively reject positions with residuals exceeding \orbitClipSigma\ times their total uncertainty. This removes \nOrbitClipped\ positions, leaving \nOrbitUsed\ positions from \nTransitsOrbit\ transits. Including the color prior, the fit gives $\chi^2=\chiSqOrbit$ for \dofOrbit\ degrees of freedom (Fig.~\ref{fig:orbit}).

The fitted correction $d=\orbColorShift\pm\orbColorShiftErr\,\mathrm{\mu m}^{-1}$ shifts the positions by \orbColorDisplacementRms\,mas rms. The inferred effective wavenumber, $\orbNuEff\pm\orbColorShiftErr\,\mathrm{\mu m}^{-1}$, agrees with the photometric value of $\orbNuEffPhot\,\mathrm{\mu m}^{-1}$, which we did not use in the fit. Fitting the color reduces $-2\ln\mathcal{L}_{\mathrm{orb}}+(d/\sigma_d)^2$ by \orbColorDeltaLnL\ and the fitted jitter from \orbitJitterNoColor\,mas to $\orbitJitter\pm\orbitJitterErr$\,mas. At the median reported uncertainty of 0.62\,mas per CCD position, the latter increases the uncertainty by less than 10\%, comparable to the corrections that \citet{ElBadry2026} apply to the transit uncertainties of most \textit{Gaia} sources.

Table~\ref{tab:main} gives the orbital elements. The supplementary file \texttt{orbit\_parameters.csv} lists the fitted parameters and their formal uncertainties. The parallax in this file precedes the zero-point correction. We hold the orbital solution fixed when fitting the relative motion of the tertiary (Appendix~\ref{app:astrometry}).

\subsection[Likelihood profiles and the parallax correction]{Likelihood profiles and the parallax correction}
\label{app:orbit}
\begin{figure}[t]
  \centering
  \includegraphics[width=\columnwidth]{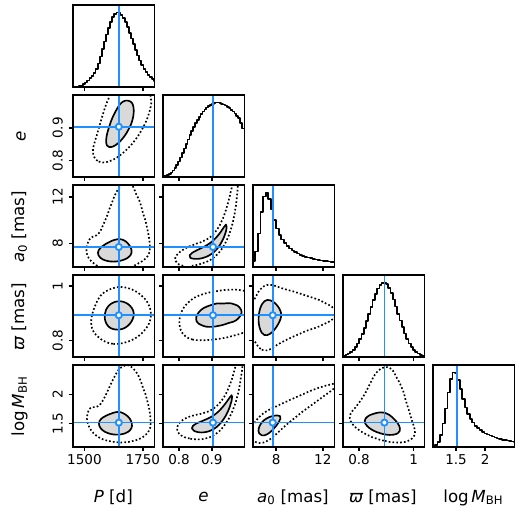}
  \caption{Orbital constraints for a primary of $\massPrimaryAdopted\,M_\odot$, using the corrected parallax. The grid spans periods from 1400 to 2100\,d in steps of 10\,d and eccentricities from 0.50 to 0.9975 in steps of 0.0025. The period scan uses the same spacing and range. For the plot we retain only $e\leq0.995$. At each retained grid point, we draw 150 realizations of the time of periastron and the nine linear astrometric parameters from their joint normal approximation. We fix the jitter at its best-fitting value for that point and weight the draws by the maximum likelihood there. The solid and dotted contours enclose 39.3\% and 86.5\% of the weight, respectively, corresponding to $1\sigma$ and $2\sigma$ for a two-dimensional Gaussian. Blue lines and circles mark the best fit. The quoted mass limits come from the profile likelihood.}
  \label{fig:orbit_corner}
\end{figure}

We estimate confidence intervals from the likelihood profiles. At each trial period, we refit all remaining parameters, including the color correction $d$. For the eccentricity profile, we retain the highest likelihood at each eccentricity on the grid described in Fig.~\ref{fig:orbit_corner}. We hold $d$ at its best-fitting value for the eccentricity and mass-function profiles. We verified that allowing $d$ to vary has little effect on either profile. The $1\sigma$ and $2\sigma$ limits correspond to increases of one and four in $-2\ln\mathcal{L}_{\mathrm{orb}}+(d/\sigma_d)^2$ above its minimum.

The physical scale of the orbit depends on the parallax. The \textit{Gaia} catalog reports no parallax zero point for the primary's SEAPipe solution. We therefore adopt the zero point of $\plxBiasZ$\,mas published for its core astrometric solution in \texttt{all\_source\_astrometry} and subtract it from the fitted parallax. We reproduce this value using ESA's implementation of the calibration of \citet{Lindegren2026} with the default effective wavenumber $\nu_0$ adopted by \textit{Gaia}. The choice of color has little effect on the correction for this source. The calibration is less certain for close pairs. The sample of \citet[Appendix~B.6]{Lindegren2026} extends down to $0.5\arcsec$, compared with $\fpeval{round(\sepTert/1000,2)}\arcsec$ for our pair.

For a dark companion, the astrometric mass function is
\begin{equation}
  f(M)=\frac{(a_0/\varpi)^3}{P^2}\,,
  \label{eq:massfunction}
\end{equation}
where $a_0$ is the angular semimajor axis of the photocenter and $\varpi$ is the corrected parallax, both in the same angular units. With $P$ in years, $f(M)$ is in solar masses.

To obtain a lower limit on the mass function, we repeat the orbital fit at fixed values of $f(M)$. At each trial, the period and parallax determine $a_0$ through Eq.~(\ref{eq:massfunction}). The $2\sigma$ lower limit is $\plxBiasFmLowTwoSigma\,M_\odot$ with the parallax correction and $\fMassLowTwoSigma\,M_\odot$ without it.

\filbreak
\subsection{A test of the orbit with blended transits}
\label{app:blended}
The \nPrimaryTest\ blended transits with projected separations above \minSepAlongScan\,mas provide a test of the orbit. We excluded these transits from the orbital fit. We recover the position of the primary in each averaged window using the two-source model of Appendix~\ref{app:windowfit}. We allow the along-scan position of the primary and the separation of the two stars to vary, retaining the LSFs, flux ratio and noise model from step~1.

The open circles in Figs.~\ref{fig:scene}d and~\ref{fig:orbit} show the recovered positions. In Fig.~\ref{fig:scene}d, we displace each point from the predicted orbit along the scan direction by the measured residual. The error bars indicate the scan direction and the formal positional uncertainty. The recovered positions agree with the orbital predictions, with an rms residual of \primaryTestRms\,mas and a median uncertainty of \primaryTestErr\,mas, including the uncertainty of the orbital prediction. We obtain $\chi^2=\primaryTestChiSq$ for \nPrimaryTest\ degrees of freedom ($p=\primaryTestProb$).
Even in transits classified as unblended, light from the tertiary may shift the measured position of the primary toward the tertiary. We do not model this effect in the orbital fit. The agreement with the positions recovered from the blended transits does not exclude shifts below the precision of this test.
\section[Euclid astrometry and photometry]{\textit{Euclid} astrometry and photometry}
\label{app:models}
\subsection[The VIS point-spread function]{The VIS point-spread function}
\label{app:euclidpsf}
\begin{figure*}
  \centering
  \includegraphics[width=\textwidth]{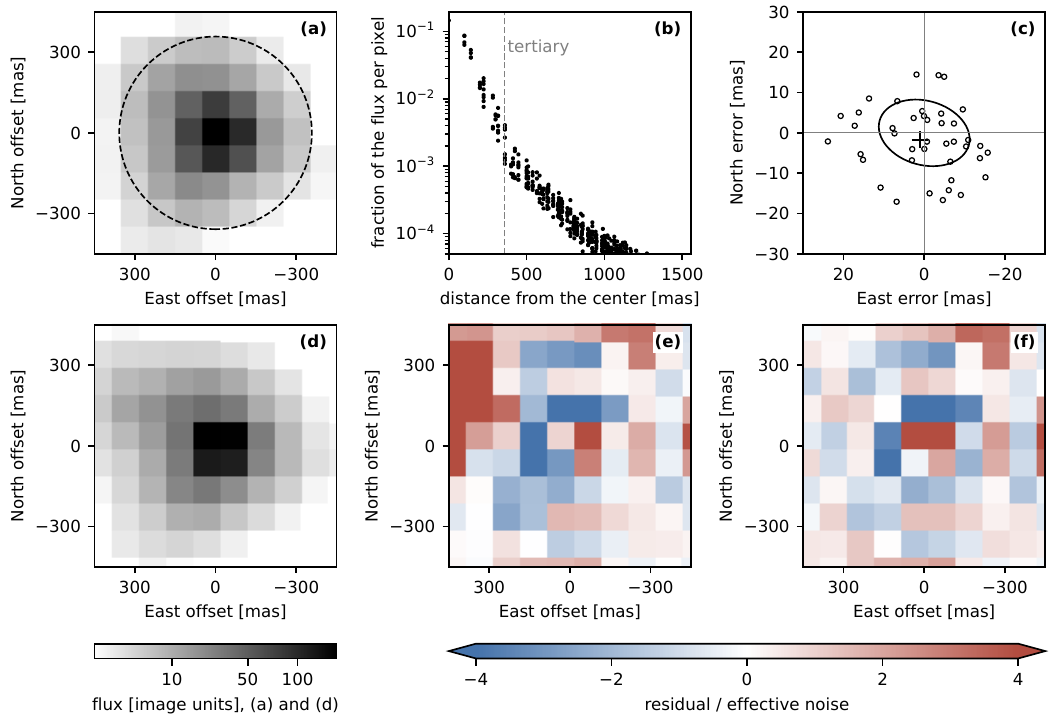}
  \caption{\textit{Euclid} VIS point-spread function, injection tests and fit to the pair. Panels (a) and (d)--(f) span $\pm450$\,mas on each axis, with north up and east to the left. We center (a) on the PSF and (d)--(f) on the primary. (a) Empirical PSF scaled to the fitted flux of the primary, on the same gray scale as the VIS image in (d). (b) Radial profile of the PSF. Each point gives the fraction of the total flux in one pixel. The dashed circle in (a) and the dashed line in (b) mark the separation of the tertiary. (c) Recovered minus injected positions in the \nInjection\ tests. The cross marks the mean offset and the ellipse shows the adopted $1\sigma$ uncertainty. (d) VIS image of the pair. (e,f) Residuals of the one-source and two-source fits, respectively, on a common color scale in units of the effective noise. We scale the pipeline noise to give a reduced $\chi^2$ of unity for the two-source fit.}
  \label{fig:euclid}
\end{figure*}

From the Q1 MER catalog we select stars of roughly the same VIS brightness as the primary. We consider sources between $5\arcsec$ and $6\arcmin$ from the primary with a point-source probability of at least 0.9. We reject a star if a catalog neighbor within $3\arcsec$ has more than 1\% of its VIS flux. Of the 15 stars that meet these criteria, we use the \nPsfStars\ with available images to construct an empirical point-spread function (PSF). We center the stellar images, normalize each by its flux and take their median. We use the resulting PSF to refit the positions and fluxes and repeat the procedure for a total of \nPsfRounds\ iterations. At the separation of the tertiary, the PSF contains about $2\times10^{-3}$ of the stellar flux per pixel (Fig.~\ref{fig:euclid}a,b).

We test the accuracy of the two-source fit by injecting companions into the images of the field stars. For each of the \nPsfStars\ stars, we inject scaled images of three other stars, one at a time, at the separation and position angle of the tertiary. We use a flux ratio of \injFluxRatio\%. In each test we exclude both stars when constructing the PSF and fit the image in the same way as the target. The \nInjection\ tests share stars and are therefore not independent. Repeating the tests with all 182 ordered pairs gives consistent results.

\subsection[The VIS position and flux ratio]{The VIS position and flux ratio}
\label{app:euclid}
We fit the Q1 VIS mosaic with two point sources on a constant background, allowing the positions and fluxes of both stars to vary. A fit with a single source leaves a prominent residual at the position of the tertiary (Fig.~\ref{fig:euclid}d--f). The two-source fit removes this residual, although significant residuals remain near the core of the primary. We find similar residuals when fitting isolated field stars. We therefore estimate the measurement uncertainties from the injection tests.

The scatter of the recovered positions gives uncertainties of \placeErrEuclidEast\,mas eastward and \placeErrEuclidNorth\,mas northward (Fig.~\ref{fig:euclid}c). For an injected flux ratio of \injFluxRatio\%, we recover a mean of \injRecovered\%. We therefore divide the measured flux ratio by the recovery factor of \injTestFactor. We take the scatter of the recovered ratios divided by the injected ratio as the relative uncertainty.

As described in Sect.~\ref{sec:data}, the primary saturates in the nominal VIS exposures but remains unsaturated in the short exposures \citep{EuclidCollaboration2026VISQ1}. Excluding its core from the fit gives a consistent flux ratio. The DR1 VIS stack from the same observing epoch gives a flux ratio of \qEuclidSameVisit\%. The other two usable DR1 visits give flux ratios of 5.5\% and 6.7\%. We adopt the difference of \qEuclidSys\ percentage points between the Q1 and DR1 measurements at the common epoch as a systematic uncertainty and add it in quadrature to the upper error of the Q1 measurement (Table~\ref{tab:euclid}). The relative positions in the two reductions agree within their uncertainties.

To convert the VIS flux ratio to $G$, we use BT-NextGen spectra \citep{Allard2012} from the BT-Settl collection of the Spanish Virtual Observatory (SVO) and passbands from the SVO Filter Profile Service \citep{Rodrigo2012,Rodrigo2020}. We vary the common metallicity from $[\mathrm{M/H}]=-2.0$ to $+0.5$. At each metallicity we match the observed $G_{\mathrm{BP}}-G_{\mathrm{RP}}$ color of the primary at $\log g=4.5$ and consider tertiary models with $\log g=5.0$ and temperatures of 2800--6500\,K. The synthetic flux ratios give $\mathcal{S}_G/\mathcal{S}_{\mathrm{VIS}}$ between \convFactorMin\ and \convFactorMax. We adopt the midpoint and half the range, $\convFactor\pm\convFactorErr$.

\begin{table}
  \caption{\textit{Euclid} astrometry and photometry.}
  \label{tab:euclid}
  \centering
  \footnotesize
  \begin{tabular}{@{}lcc@{}}
    \hline\hline
    Quantity & Value & Unit \\
    \hline
    VIS epoch $t_E$ & 2024.69 & yr \\
    Separation & \sepTert & mas \\
    Position angle & \paTert & deg \\
    Positional uncertainty (East, North) & (\placeErrEuclidEast, \placeErrEuclidNorth) & mas \\
    $\mathcal{S}_{\mathrm{VIS}}$ & $\qEuclid^{+\qEuclidErrTotal}_{-\qEuclidErr}$ & \% \\
    $\mathcal{S}_{Y_E}$ & $\qNispY\pm\qNispYErr$ & \% \\
    $\mathcal{S}_{H_E}$ & $\qNispH\pm\qNispHErr$ & \% \\
    \hline
  \end{tabular}
  \tablefoot{Positions and flux ratios are relative to the primary. The upper error of the VIS flux ratio includes the systematic uncertainty associated with saturation. We fix the relative position to the VIS measurement in the near-infrared fits.}
\end{table}

\subsection[Near-infrared flux ratios]{Near-infrared flux ratios}
\label{app:nisp}
The two stars are separated by only 1.2 NISP pixels. At this separation, small errors in the PSF can mimic the light of the tertiary. We therefore use nearby stars of similar brightness, which we assume to be single, both to construct the PSF and to calibrate the measurement of the flux ratio.

For each visit and band in \textit{Euclid} DR1, we require valid data within three pixels of the peak for the target and at least five comparison stars (Appendix~\ref{app:euclidpsf}). The median of the centered, normalized comparison images gives the PSF. We fit two point sources and a constant background within five pixels of the target centroid, weighting each pixel by its inverse variance. We fit the primary position and both fluxes, fixing the separation and position angle to the VIS values.

The fit residuals exceed the expected pixel noise. To estimate the bias, we repeat the fit on each comparison star, omitting it from the PSF. We place the second source at the same offset as the tertiary. If the comparison star is single, the true flux of this second source is zero. We allow its fitted flux to be positive or negative. We subtract the mean apparent flux ratio of the comparison stars from the target measurement in each visit and band.

We test this correction by injecting companions at the VIS offset with a flux ratio of \nispInjected\%. For each comparison star we inject scaled images of three other stars, one at a time, excluding both stars from the PSF. In $Y_E$ and $H_E$ the mean corrected ratio agrees with the injected value. We add the scatter of the recovered ratios and the standard error of the bias correction in quadrature. This gives an uncertainty of \nispFrameErrMin--\nispFrameErrMax\ percentage points per visit. Weighting each visit by its inverse variance, we obtain $(\qNispY\pm\qNispYErr)$\% from \nNispFramesY\ visits in $Y_E$ and $(\qNispH\pm\qNispHErr)$\% from \nNispFramesH\ visits in $H_E$ (Fig.~\ref{fig:cmd}b). The primary is near the saturation limit in $J_E$, and we obtain no reliable measurement in this band.
\section{The two-step fit of the \textit{Gaia} windows}
\label{app:window}

\subsection[Measuring the along-scan separations]{Measuring the along-scan separations}
\label{app:windowfit}
In step~1 we fit a separate along-scan separation $s_t$ for each transit $t$ without assuming a model for the relative motion. We fix the orbit of the primary to the best-fitting solution of Appendix~\ref{app:cut}. The windows refer to the published \textit{Gaia} positions, whereas the orbit predicts positions at the fitted color. We neglect this difference of \orbColorDisplacementRms\,mas rms, which is small compared with the median separation uncertainty of \placeErrMedian\,mas.

\subsubsection[The window model]{The window model}
We project the catalog separation onto each scan and retain the \nTransitsFit\ transits with an absolute projected separation greater than \minSepAlongScan\,mas. At smaller separations the tertiary falls on the core of the primary, where the measurement is particularly sensitive to errors in the LSF. Of the retained transits, \nTransitsOrbit\ contribute positions to the orbit fit. \textit{Gaia} classifies the remaining \fpeval{\nTransitsFit-\nTransitsOrbit} as blended. We exclude the \nWindowsLeftOut\ CCD windows rejected in the orbit fit. One contains a probable cosmic ray. In another window we exclude a single sample that exceeds the initial model by more than $\sampleClipSigma\sigma$. We average the background-subtracted counts over the retained CCD crossings (Appendix~\ref{app:reduction}). This gives \nTransitsFit\ windows with \nSampAL\ samples each.

We model the stellar counts in each CCD sample as the sum of the contributions from the two stars,
\begin{equation}
  F_{tci}=f_t\left[
  \underbrace{L_g(x_{tci})}_{\text{primary}}+
  \underbrace{\mathcal{S}_G\,L_g(x_{tci}-s_t)}_{\text{tertiary}}
  \right].
  \label{eq:ccdstellar}
\end{equation}
Here $x_{tci}$ is the along-scan offset of sample $i$ in CCD crossing $c$ of transit $t$ from the predicted position of the primary. We use the same LSF $L_g$ for both stars and all CCDs in field of view $g$ (Appendix~\ref{app:lsf}). We fit the primary flux $f_t$ and the separation $s_t$ separately for each transit. The flux ratio $\mathcal{S}_G$ is common to all transits.

We average the predicted counts over the same $n_{ti}$ CCD crossings as the observations and add a constant residual background $b_t$ for each transit,
\begin{equation}
  M_{ti}=\frac{1}{n_{ti}}\sum_c F_{tci}+b_t .
  \label{eq:window}
\end{equation}

\subsubsection[The fit and its uncertainties]{The fit and its uncertainties}
The Gaussian likelihood $\mathcal{L}_1$ of Eq.~(\ref{eq:like}) compares the averaged counts $W_{ti}$ with the model $M_{ti}$, with uncertainties given by the noise model of Appendix~\ref{app:lsfnoise}. The \textit{Euclid} position and the expected $G$-band flux ratio serve only as starting values. We initially assume zero relative motion and a Gaussian LSF of full width at half maximum $\lambda/D$.

We maximize $\mathcal{L}_1$ with L-BFGS-B over \nSearchNumbers\ parameters (Table~\ref{tab:params}), of which \nTransitsFit\ are individual along-scan separations. The remaining 23 describe the two LSFs, the flux ratio and the noise. For fixed values of these shared parameters, the transits are independent. At each trial we solve for the primary flux and residual background of each transit by weighted linear least squares. The initial weights follow from the observed counts, background, read noise and noise floor. Since the weights depend on the predicted counts, we perform four iterations, updating the weights after each solution.

To check for local maxima, we vary each separation by up to 120\,mas in either direction in steps of 10\,mas, holding the other parameters of the search fixed. We repeat the fit starting from the best separation for each transit. The scan finds no higher maximum. In one transit, a secondary maximum lies 50\,mas from the adopted solution. The formal uncertainties follow from the curvature of the likelihood at its maximum. We compute the Hessian $H$ of $-2\ln\mathcal{L}_1$ by finite differences in the \nSearchNumbers\ parameters, solving again for the fluxes and backgrounds at each evaluation. The formal covariance of these parameters is $2H^{-1}$. Halving the finite-difference step changes the uncertainties by less than 2\%.

The fitted separations are correlated because all transits share the same flux ratio and those in each field of view share the same LSF. We extract the covariance matrix of the separations, $\mathsf{C}_s$, from the full covariance matrix of the fit. The formal uncertainties range from \placeErrMin\ to \placeErrMax\,mas, with a median of \placeErrMedian\,mas. We also fit the \nTransitsClose\ transits excluded by the separation cut. In \nCloseBeyondThree\ of these, the measured separation differs from the prediction of step~2 by more than $3\sigma$. This illustrates the limitations of the adopted LSF at small separations.

\subsection[Measuring the relative motion]{Measuring the relative motion}
\label{app:astrometry}
\subsubsection[The astrometric model]{The astrometric model}
Both \textit{Gaia} and \textit{Euclid} measure the position of the tertiary relative to the luminous primary. In step~2 we seek its motion relative to the barycenter of the inner binary. We therefore add the predicted orbital displacement of the primary, $\boldsymbol{O}(t)$, to the measured separation at each epoch. For \textit{Gaia} we project this displacement along the scan.

We fit the apparent position $\boldsymbol{d}_E$ of the tertiary relative to the barycenter at the \textit{Euclid} epoch $t_E$, its relative proper motion $\boldsymbol{\mu}$ and its relative parallax $\Delta\varpi$ (tertiary minus binary). We assume constant relative proper motion over the observing interval. This includes any projected motion in the outer orbit. The apparent position at $t_E$ already includes the relative parallactic displacement. We therefore model only the change in this displacement between $t_E$ and each \textit{Gaia} transit. The corresponding along-scan parallax factor is
\begin{equation}
  p_t = \left[ \boldsymbol{F}(t) - \boldsymbol{F}(t_E) \right] \cdot \boldsymbol{n}_t .
  \label{eq:plxfactor}
\end{equation}
Here $\boldsymbol{F}$ contains the east and north parallax factors and $\boldsymbol{n}_t=(\sin\psi_t,\cos\psi_t)$ is the unit vector along the scan at angle $\psi_t$. We use the tabulated \textit{Gaia} parallax factors and approximate \textit{Euclid}'s position by Earth's barycentric position. Given \href{https://www.esa.int/media/webb-and-gaia-welcome-euclid-to-l2}{\textit{Euclid}'s distance from Earth}, the resulting positional error is less than 0.02\,mas at the fitted relative parallax.

\subsubsection[The uncertainties and the fit]{The uncertainties and the fit}

The covariance matrix in Eq.~(\ref{eq:reml}) combines the measurement uncertainties and the astrometric jitter,
\begin{equation}
  \mathsf{C}(j) =
  \begin{pmatrix}
    \mathsf{C}_s + j^2\mathsf{I} & 0 \\
    0 & \mathsf{C}_E
  \end{pmatrix}.
  \label{eq:cov}
\end{equation}

\textit{Measurement errors.} We extract the covariance matrix $\mathsf{C}_s$ of the \nTransitsFit\ along-scan separations from the full covariance matrix of the window fit. The median formal uncertainty is \placeErrMedian\,mas. The covariance matrix $\mathsf{C}_E$ of the \textit{Euclid} position follows from the injection tests (Appendix~\ref{app:euclidpsf}), which give uncertainties of \placeErrEuclidEast\,mas eastward and \placeErrEuclidNorth\,mas northward.

\textit{Astrometric jitter.} The scatter of the \textit{Gaia} separations about the fitted motion exceeds that expected from the measurement uncertainties alone. With $j=0$, we obtain $\chi^2=\chiSqPlacesNoJitter$ for \nTransitsFit\ separations. Variations in the LSF between CCDs may introduce correlations between neighboring samples that our noise model neglects. The two stars share the same color factor in each window. We use the same LSF for both and neglect any differential shift due to their different colors. Both approximations may contribute to the scatter. We account for this excess scatter by adding an independent variance $j^2$ to each \textit{Gaia} separation.

For each trial value of $j$, we maximize $\mathcal{L}_2$ over the five astrometric parameters. We estimate $j$ by restricted maximum likelihood, accounting for the degrees of freedom used in fitting these parameters. The fitted jitter, $j=\placeJitter\pm\placeJitterErr$\,mas, is comparable to the median formal measurement uncertainty. Table~\ref{tab:main} gives the resulting astrometric solution.

\textit{Orbital uncertainty.} The uncertainty in the orbital solution is small compared with the measurement errors and the astrometric jitter. At the \textit{Gaia} transits, the uncertainty in the predicted along-scan position of the barycenter has a median of \orbGaiaErrMedian\,mas and a maximum of \orbGaiaErrMax\,mas. At the \textit{Euclid} epoch, the uncertainties in the orbital displacement of the primary are \orbEuclidErrEast\,mas eastward and \orbEuclidErrNorth\,mas northward. We therefore hold the orbital solution fixed. Propagating its uncertainties to first order changes each component of the relative proper motion by less than $\orbMuShiftMax\sigma$.

\begin{table}
  \caption{Parameters of the two fits and the adopted orbit.}
  \label{tab:params}
  \centering
  \footnotesize
  \setlength{\tabcolsep}{3pt}
  \begin{tabular}{@{}lcc@{}}
    \hline\hline
    Quantity & Number & Value \\
    \hline
    \multicolumn{3}{@{}l}{\textit{Step 1, the window fit}} \\
    Along-scan separation $s_t$                & \nTransitsFit & errors \placeErrMin--\placeErrMax\,mas \\
    Flux ratio $\mathcal{S}_G$                             & 1 & $\qFit\pm\qFitErr$\,\% \\
    Line-spread functions $L_g$                & \fpeval{\nSearchNumbers-\nTransitsFit-3} & Fig.~\ref{fig:lsf} \\
    Noise floor $\sigma_0$                     & 1 & $\noiseFloor\pm\noiseFloorErr$\,e$^-$ \\
    Flank amplitude $\epsilon_w$                       & 1 & $\noiseFlank\pm\noiseFlankErr$\,\% \\
    Flux $f_t$ and level $b_t$ (solved)        & \nSolvedNumbers & \\
    \multicolumn{3}{@{}l}{\textit{Step 2, the motion}} \\
    Offset $\boldsymbol{d}_E$, motion $\boldsymbol{\mu}$ & 4 & Table~\ref{tab:main} \\
    Relative parallax $\Delta\varpi$          & 1 & $\relPlx\pm\relPlxErr$\,mas \\
    Jitter in separation $j$                  & 1 & $\placeJitter\pm\placeJitterErr$\,mas \\
    \multicolumn{3}{@{}l}{\textit{Held from the orbit fit}} \\
    Orbit of the primary                      & 12 & Appendix~\ref{app:cut} \\
    \hline
  \end{tabular}
  \tablefoot{Step~1 uses Eqs.~(\ref{eq:like}), (\ref{eq:ccdstellar}), (\ref{eq:window}), (\ref{eq:variance}) and (\ref{eq:flank}). Step~2 uses Eqs.~(\ref{eq:offset}), (\ref{eq:reml}), (\ref{eq:plxfactor}) and (\ref{eq:cov}). We hold the orbit fixed in step~2.}
\end{table}

\begin{figure}
  \centering
  \includegraphics[width=\columnwidth]{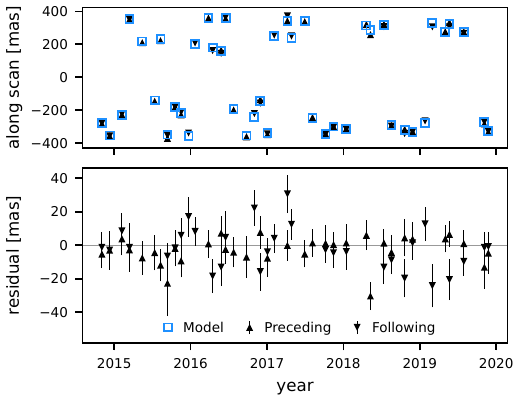}
  \caption{Along-scan separations measured in the \nTransitsFit\ transits (step~1) and residuals relative to the model of step~2 as a function of time. Filled triangles point up for the preceding field of view and down for the following field of view. Open blue squares show the model of step~2. The error bars combine the formal uncertainty in each separation and the jitter $j$ in quadrature.}
  \label{fig:places}
\end{figure}

\subsection[Tests of the relative motion]{Tests of the relative motion}
\label{app:causes}
We test whether the fitted relative proper motion is consistent with zero and whether it agrees with the motion of the tertiary relative to the binary barycenter inferred from the \textit{Gaia} catalog. We compare the east and north components jointly using a $\chi^2$ test with two degrees of freedom and the full covariance of our measurement. For the catalog comparison, we add the reported variances of the two components. We neglect the correlation between the catalog components and the correlation between the two estimates, which share \textit{Gaia} transits. We obtain $p=\chanceZeroMotion$ for zero relative motion and $p=\chanceCatalogue$ for the catalog motion. The latter corresponds to about $2.6\sigma$ in a two-sided Gaussian test.

We test our ability to recover a known change in relative proper motion. We subtract the fitted light of the tertiary from all \Ntransits\ transits and add it back at positions corresponding to the modified motion. We repeat both steps of the fit using the original selection of transits and samples. For changes of \injChange\,mas\,yr$^{-1}$ in either component, we recover \injResponseMin--\injResponseMax\% of the imposed change. Residual light at the original positions may account for part of the difference. This test cannot reveal a bias already present in the original measurement.

We also vary the transit selection, the spline spacing, the noise model and the treatment of the covariance. Neither component of the relative proper motion changes by more than $\variantShiftSigma\sigma$. Among the fits using both fields of view, the $p$-value for agreement with the catalog motion ranges from \chanceCatalogueVariantLow\ to \chanceCatalogueVariantHigh.
\end{appendix}

\end{document}